\documentclass[showpacs,aps,prd,nofootinbib,floatfix,amsmath,amssymb]{revtex4}
\usepackage{graphicx}
\usepackage{physics}
\usepackage{amssymb}
\begin{document}

\makeatletter
%Feynman slash
\newbox\slashbox \setbox\slashbox=\hbox{$/$}
\newbox\Slashbox \setbox\Slashbox=\hbox{\large$/$}
\def\pFMslash#1{\setbox\@tempboxa=\hbox{$#1$}
  \@tempdima=0.5\wd\slashbox \advance\@tempdima 0.5\wd\@tempboxa
  \copy\slashbox \kern-\@tempdima \box\@tempboxa}
\def\pFMSlash#1{\setbox\@tempboxa=\hbox{$#1$}
  \@tempdima=0.5\wd\Slashbox \advance\@tempdima 0.5\wd\@tempboxa
  \copy\Slashbox \kern-\@tempdima \box\@tempboxa}
\def\FMslash{\protect\pFMslash}
\def\FMSlash{\protect\pFMSlash}
\def\miss#1{\ifmmode{/\mkern-11mu #1}\else{${/\mkern-11mu #1}$}\fi}
%%%% Uso:  \pFMSlash{p}
\makeatother

%\tightenli
\title{Heat kernel approach to the ultraviolet structure of Yang-Mills theories with universal extra dimensions}
\author{J. A. Ahuatzi-Avenda\~no, A. J. Correa-Le\' on, H. Novales-S\' anchez, A. Sierra-Mart\'\i nez, and J. J. Toscano}
\address{Facultad de Ciencias F\'{\i}sico Matem\'aticas,
Benem\'erita Universidad Aut\'onoma de Puebla, Apartado Postal
1152, Puebla, Puebla, M\'exico. }
\begin{abstract}
We investigate the one-loop impact of $n$ flat extra dimensions on the effective action of a pure Yang-Mills theory, within the framework of the heat kernel technique. The non-local covariant Barvinsky-Vilkovisky expansion for the trace of the heat kernel was applied to calculate the functional determinants arising from the integration of the standard and Kaluza-Klein (KK) quantum fluctuations and regularized through dimensional regularization. Focusing on the ultraviolet limit, the Schwinger-DeWitt expansion is reproduced and the Seeley-DeWitt coefficients are studied. We explicitly calculate the KK contributions to the Seeley-DeWitt coefficients up to order $a_3(x)$ and analyze higher orders qualitatively. Except for the vanishing coefficient $a_1(x)$, all coefficients receive non-trivial local contributions. Notably, the KK contribution to the vacuum energy density is found to be finite due to the compensation to the Gamma function poles by the trivial zeros of the Riemann zeta function. The resemblance of this result to the Casimir effect is commented. For higher-order coefficients, divergences arise from the poles of Epstein zeta functions when $n \geq 2\mathbf{n}-4$, where $2\mathbf{n}$ is the dimension of the Seeley-DeWitt coefficient; these ultraviolet divergences are consistently renormalizable within the effective field theory approach. Finally, we examine the coupling constant beta function under these new KK contributions. Due to the value $\zeta(0)=-\frac{1}{2}$, a competition between gauge and scalar KK modes triggers screening and anti-screening effects, respectively. This mechanism preserves asymptotic freedom for $n=1$, suppresses it for $2\leq n\leq 10$, and restores it for $n\geq 11$. The associated Landau poles emerge within $10^7\text{ GeV} \leq \Lambda_{\text{Landau}} \leq 10^{30}\text{ GeV}$ for an electroweak reference scale, indicating that the theory maintains a robust perturbative regime over a wide energy range.

\end{abstract}
%\pacs{}

\maketitle

\section{Introduction}
\label{I}The hypothesis of additional spatial dimensions—originating from early attempts to unify electromagnetism and gravitation~\cite{Nordstrom,Kaluza,Klein}—has culminated in modern unified frameworks such as superstring and $M$-theory~\cite{Veneziano,Nielsen,KoNi1,KoNi2,Nambu,Susskind1,Susskind2,Lovelace,Ramond,WeZu,SchSch,Schwarz,Witten}. Interest in their phenomenological implications has intensified with scenarios featuring TeV-scale extra dimensions~\cite{A,ADD,AADD}. Consequently, upcoming high-energy facilities like the ILC~\cite{ILC1,ILC2}, CLIC~\cite{CLIC1,CLIC2, CLIC3}, CEPC~\cite{CEPC1,CEPC2}, and SPPC~\cite{JT,SPPC1,SPPC2} will provide the experimental precision necessary to probe these effects, demanding a robust effective field theory approach for systematic predictions.\\

In this paper, we investigate the one-loop ultraviolet (UV) structure of a Yang-Mills theory with $n$ flat extra dimensions. Following the well-known Universal Extra Dimensions framework~\cite{ACD1}, we focus our analysis on pure Yang-Mills theory without matter fields. This work extends our previous studies~\cite{OPRM,OPBV}, where we examined the gauge structure, degrees of freedom, and mass spectrum of the effective theory~\cite{OPRM}, as well as its quantization~\cite{OPBV} via the Batalin-Vilkovisky (BV) formalism~\cite{BV1,BV2}.\\

Our starting point is a theory with $n$ extra dimensions, valid at energy scales $\Lambda \gg R^{-1}$ where $R$ represents the size of the extra dimensions. At these scales, the compact dimensions—assumed to be compactified on circles of equal radius $R$ and factored into a direct product—appear effectively infinite. Consequently, the theory is governed by the extended groups $ISO(1,3+n)$ and $SU(N, {\cal M}^{4+n})$\footnote{We denote the gauge group $SU(N)$ in terms of its base manifold to clarify that the additional gauge fields result from higher dimensionality, rather than from enlarging the Lie algebra.}. The transition to the low-energy regime involves reducing these symmetries to the four-dimensional $ISO(1,3)$ and $SU(N,{\cal M}^4)$ groups. This reduction is achieved through a canonical transformation that maps high-energy covariant objects onto their low-energy counterparts~\cite{OPRM}. This map was implemented within the field-antifield formalism to ensure that the antibracket structure remains invariant~\cite{OPBV}. While preliminary results have been reported~\cite{PRDYM, PRDQED, JPGHIGGS, JPGS, OPT1, OPT2, OPT3}, a comprehensive treatment of the structural basis remains missing. This paper, together with our previous works~\cite{OPRM,OPBV}, fills that gap by providing a unified classical and quantum description. Specifically, the present work addresses the UV structure at the one-loop level and its renormalization within the framework of effective field theories.\\

The main goal of this work is to study the divergent one-loop structure of the effective action, which results from integrating out quantum fluctuations of both standard and KK excitations within the path integral framework. In this effective theory, besides the standard divergences arising from short-distance effects in Minkowski space-time, there is another potential source of divergences stemming from sums on the infinite number of KK excitations, which result from the compactification process. A key objective is to analyze the divergent structure of these summations. To treat these divergent sums and integrals, we will apply dimensional regularization. Their respective divergences will manifest as poles in the Epstein zeta~\cite{EZF} and Gamma functions. As argued in ~\cite{JPGHIGGS}, the divergences arising from discrete sums correspond to very high energy effects (UV divergences), which can be interpreted as small-distance effects on the compact manifold. Specifically, as we will see below, in the case of pure Yang-Mills theories, these divergences originate from the simple pole of the Riemann zeta function, which governs the singular behavior of the Epstein zeta function in this context.\\

To investigate the UV behavior of the theory, the divergent structure of the extra-dimensional Yang-Mills theory is evaluated by computing the one-loop effective action in a manifestly gauge-covariant manner. This is achieved by employing the heat kernel technique, which provides a powerful, gauge-invariant, and coordinate-independent framework for curved spacetime framework to regularize the one-loop quantum corrections. In particular, we utilize the standard Schwinger-DeWitt~\cite{HK,HKD} asymptotic expansion as the proper-time parameter $s\to 0$, which allows for a systematic extraction of the Seeley-DeWitt coefficients that govern the local UV divergences of the effective action. Beyond this short-time asymptotic regime, a more comprehensive approach to studying the heat kernel exists in the framework developed by Barvinsky and Vilkovisky~\cite{BVExpansion,Codello}. While the standard Schwinger-DeWitt expansion is intrinsically a local expansion valid strictly in the UV $(s \to 0)$ limit, the Barvinsky-Vilkovisky covariant perturbation theory expands the heat kernel in a power series of the curvatures with non-local form factors, remaining robust from the UV all the way to the IR regime. However, in our higher-dimensional Yang-Mills theory, we restrict our analysis exclusively to the UV domain via the local small-$s$ expansion. This choice is physically justified by the fact that the KK excitations are inherently massive, thereby ensuring that they do not generate any IR divergences that would otherwise necessitate the full non-local machinery of the Barvinsky-Vilkovisky formalism. Consequently, the local expansion remains perfectly sufficient to systematically isolate the one-loop UV divergent structure and compute the corresponding Seeley-DeWitt coefficients. In order to investigate the divergent impact of KK excitations through discrete sums, we will compute the Seeley-DeWitt coefficients up to order $a_3(x)$. To ensure the utmost rigor in our mathematical framework, our definitive starting point will be the full Barvinsky-Vilkovisky covariant expansion; from this comprehensive structure, we will subsequently take the local limit or Schwinger-DeWitt series $(s \to 0)$ to systematically evaluate the divergent impact of KK excitations through discrete sums and compute the Seeley-DeWitt coefficients up to order $a_3(x)$.\\

To preserve gauge invariance in the effective action with respect to the low-energy group, we introduce a gauge-fixing procedure that manifestly preserves invariance under the
$SU(N,{\cal M}^4)$ group. This is achieved through the Background Field Method (BFM)~\cite{BFM}, a technique that ensures the action maintains explicit gauge invariance under background field transformations. This method consists of splitting each field into its classical and quantum components, with only the latter appearing in the path integral. In particular, the gauge field $A^{(\underline{0})a\mu}(x)$ is decomposed as $A^{(\underline{0})a\mu}(x)\to \bar{A}^{(\underline{0})a\mu}(x)+Q^{(\underline{0})a\mu}(x)$, where $\bar{A}^{(\underline{0})a\mu}(x)$ and $Q^{(\underline{0})a\mu}(x)$ represent the classical and quantum components, respectively. In principle, all fields—including the KK excitations—should be decomposed into classical and quantum components. However, since we are interested in studying one-loop quantum effects exclusively on the standard theory, we do not introduce classical components for the KK excitations or the ghost fields. This approach is justified because, as will be shown later, it is possible to fix the gauge for the KK excitations  $A^{(\underline{k})a \mu}(x)$ in a manner that is covariant under the $SU(N,{\cal M}^4)$ group.\\

As previously mentioned, we will derive the effective action by integrating out the quantum fluctuations from the extra dimensions, including Seeley-DeWitt coefficients up to order $a_3(x)$. While in standard Yang-Mills theory on a flat background the divergent UV one-loop structure is contained within the $a_2(x)$ coefficient, in our framework the infinite summation over KK excitations can lead to divergences in higher-order coefficients. A key objective of this work is to examine the UV nature of these divergences and their renormalization within the framework of effective field theories. This is the primary purpose for including the non-trivial calculation of the $a_3(x)$ coefficient.\\

Another crucial aspect we examine in detail is how KK excitations modify the beta function of the coupling constant. As demonstrated below, the combined contribution of an infinite number of KK excitations leads to surprising results regarding the anti-screening phenomenon in Yang-Mills theories.\\

The rest of the paper is organized as follows. In Sec.~\ref{FAF}, the BRST structure of the action previously derived in Ref.~\cite{OPBV} is briefly reviewed. Sec.~\ref{EA} is devoted to deriving the effective action using the heat kernel technique. Here the UV structure associated with the Seeley-DeWitt coefficients is investigated, and their renormalization is discussed from the effective field theory perspective. In Sec.~\ref{BF} we investigate how the beta function behaves as the number of extra dimensions varies. Finally, Sec.~\ref{C} presents our conclusions.

\section{The BRST-invariant theory}
\label{FAF} This section briefly reviews the main results given in references \cite{OPRM} and \cite{OPBV}. Only those results relevant to the calculation of the effective action, $\Gamma[\bar{A}^{(\underline{0})}]$, will be presented.\\

In accordance with our discussion presented in the Introduction, our starting point is an effective gauge field theory governed by the extended group ${\rm ISO}(1,3+n) \times {\rm SU}(N,{\mathcal M}^{d})$, and whose gauge parameters are defined all over the spacetime $\mathcal{M}^{d}=\mathcal{M}^{4}\times\mathcal{N}^{n} $. Since the theory is not renormalizable in Dyson's sense, the corresponding action consists of an infinite series of Lorentz- and gauge-invariant terms of increasing canonical dimension, that is,
\begin{equation}
\label{ea}
S_{\rm eff}[{\cal A}^a_M]=\int d^{\,4}x\,d^{\,n}\bar{x} \,\,\left[{\cal L}^d_{YM}+\sum_{\textbf{d}} \frac{\lambda_{\textbf{d}}}{\Lambda^{\textbf{d}}}\,{\cal L}^{(\textbf{d}+d)}\left({\cal F}^a_{MN},{\cal D}^{ab}_A {\cal F}^b_{MN}\right)\right]\, ,
\end{equation}
where
\begin{eqnarray}
\label{LGD}
 {\cal L}^d_{YM}=-\frac{1}{4}{\cal F}^a_{MN}(x,\bar x){\cal F}^{MN}_a(x,\bar x)\, ,
\end{eqnarray}
with
\begin{equation}
\label{YMC}
{\cal F}^a_{MN}(x,\bar x)=\partial_M {\cal A}^a_N(x,\bar x)-\partial_N {\cal A}^a_M(x,\bar x)+g_df^{abc}{\cal A}^b_M(x,\bar x){\cal A}^c_N(x,\bar x)\, .
\end{equation}
In this expression, $g_{d}$ and $f^{abc}$ are the coupling constant and the structure constants of the ${\rm SU}(N,{\cal M}^d)$ group. We will use a metric with signature $g=diag(1,-1,-1,\cdots)$. In Eq.~(\ref{ea}), ${\cal L}^{(\textbf{d}+d)}$ represents gauge- and Lorentz-invariant interactions of canonical dimension greater than $d=4+n$, formulated from curvatures ${\cal F}^a_{MN}$ and its covariant derivatives ${\cal D}^{ab}_{M} {\cal F}^{b}_{MN}$, multiplied by unknown coupling constants $ \lambda_{\textbf{d}}/\Lambda^{\textbf{d}} $. The Lagrangian given by  Eq.~\eqref{LGD} corresponds to a straightforward extension of the functional structure of the well-known Yang-Mills Lagrangian from four dimensions to $ d $ dimensions. Terms of greater canonical dimension are suppressed by inverse powers of a fundamental scale $\Lambda$, which is assumed to be far above the explored energies. In fact, according to the effective Lagrangian approach, this theory is valid only for energies less than $\Lambda$. As already commented in the Introduction, we assume that the size of the extra dimensions is so large compared with these energies that it actually can be considered as infinite. This justifies the ${\rm ISO}(1,3+n)$ description of the effective theory~\eqref{ea}. Note that the Lagrangian of Eq.~\eqref{LGD} does not depend on the $\Lambda$ scale, although it does depend on the dimensionful coupling constant $g_{d}$, which must be rescaled to obtain the correct dimensionless Yang-Mills coupling. As shown in Ref.~\cite{OPRM}, this rescaling of the coupling constant is naturally given by the compactification scale $R^{-1}$, since only then is it possible to make contact with the usual theory. As argued in~\cite{OPRM}, the dominant contributions arise from the $d$-dimensional version of the standard theory given in Eq.~(\ref{LGD}); thus, we shall henceforth focus exclusively on this part. However, as will be shown, the terms of dimension greater than $d$, ${\cal L}^{(\textbf{d}+d)}$, play a central role in the renormalization of the theory within the framework of effective field theories.\\

We will focus on the $d$-dimensional version of the Yang-Mills theory given by Lagrangian~(\ref{LGD}). The corresponding action will be denoted by
\begin{equation}
\label{CA}
S_0[{\cal A}^a_M]=\int d^4x\,d^n\bar{x} \left[-\frac{1}{4}{\cal F}^a_{MN}(x,\bar{x}){\cal F}_a^{M N}(x,\bar{x})\right]\, .
\end{equation}

The quantization of gauge systems is notoriously non-trivial due to the indefiniteness of the path integral. The BV formalism addresses this by extending the configuration space, introducing an antifield $\Phi^*_A$ for each field $\Phi^A$, and defining an extended action $S$. Within this space, a symplectic structure known as the antibracket $(\cdot , \cdot )$ is established. The resulting master equation, $(S,S)=0$, ensures BRST invariance, while the gauge-fixing procedure is implemented via a suitable gauge-fixing fermion $\Psi$~\cite{PR,DA}. \\

Within the BV formalism, the usual configuration space of the gauge fields is extended by treating the gauge parameters $\alpha^a(x,\bar x)$ of the group $SU(N,{\cal M}^{4+n})$ as genuine degrees of freedom, since they are necessary for the quantization of the theory. This is achieved by introducing an anticommuting (fermionic) ghost field ${\cal C}^a (x,\bar x)$ for each gauge parameter $\alpha^a(x,\bar x)$. Within this formalism, each field $\Phi^A=\{{\cal A}^{a M}(x,\bar x), {\cal C}^a(x,\bar x)\}$ is associated with a corresponding antifield $\Phi^*_A(x,\bar x)=\{ {\cal A}^*_{a M}(x,\bar x),{\cal C}^*_a(x,\bar x)\}$. These antifields transform under the same representations of the extended Lorentz and gauge groups as their field counterparts, albeit with opposite statistics. The proper solution $S_m[\Phi^A, \Phi^*_A]$ of the master equation, known as the minimal proper solution, remains degenerate and is therefore unsuitable for quantization. Consequently, a gauge-fixing procedure must be introduced to quantize the theory. To fix the gauge, one must introduce the so-called trivial pairs $(\bar{\cal{C}}^a, {\cal }B^a)$, consisting of fermionic antighosts and bosonic auxiliary fields, respectively. The corresponding antifields are also introduced. The introduction of these antighost fields is essential for defining the gauge-fixing fermion $\Psi$, which is a functional of both the trivial pairs and the gauge-fixing functions. In this context, the additive ghost number ($gh$) plays a crucial role in ensuring the consistency of the theory. Specifically, the gauge-fixing fermion $\Psi$ must carry a ghost number of $-1$. This requirement necessitates the introduction of the antighost fields $\bar{{\cal C}}^a$, which are assigned $gh(\bar{{\cal C}}^a)=-1$, in contrast to the ghosts ${\cal C}^a$ with $gh({\cal C}^a)=1$. Consequently, $\Psi$ is constructed as a ghost-number-negative functional, typically involving a product of the antighosts and the gauge-fixing functions. Furthermore, the elimination of the antifields through the identification $\Phi^*_A=\delta \Psi/\delta \Phi^A$ is formally equivalent to the gauge-fixing procedure, effectively breaking the underlying degeneracy of the theory.\\

The proper non-minimal solution of the master equation is given by~\cite{OPBV}:
\begin{eqnarray}
\label{PSF}
S[\Phi,\Phi^*]&=&\int d^4x d^n\bar{x}\Biggl \{ -\frac{1}{4}{\cal F}^a_{MN}(x,\bar{x}){\cal F}_a^{M N}(x,\bar{x})+{\cal A}^*_{aM}(x,\bar{x}){\cal D}^{abM}{\cal C}^b(x,\bar{x})\nonumber \\
&&+\frac{g_{d}}{2}f^{abc}{\cal C}^*_{a}(x,\bar{x}){\cal C}^b(x,\bar{x}) {\cal C}^c(x,\bar{x})+\bar{{\cal C}}^*_a(x,\bar{x}){\cal B}^a(x,\bar{x})\Biggr \} \, .
\end{eqnarray}

We define the gauge-fixing fermion $\Psi$ as~\cite{OPBV}:
\begin{equation}
\label{FerFun}
\Psi[\Phi]=\int d^4x d^n\bar{x}\, \bar{{\cal C}}^a(x,\bar{x})\left[f^a+\frac{\xi}{2}{\cal B}^a(x,\bar{x})\right]\, ,
\end{equation}
where $f^a$ is a function on the fields $\Phi^A$ and its derivatives, whereas $\xi$ is the gauge-fixing parameter. In this work we introduce a gauge-fixing procedure that allows us to construct a fundamental path integral that preserves gauge invariance respect the standard group ${\rm SU}(N,{\mathcal M}^{4})$. But before implementing an appropriate gauge-fixing procedure for this purpose, we must move from the high-energy description to the low-energy description.\\

To preserve the essence of the theory, canonical transformations must be applied when transitioning from the high- to the low-energy regime. At low energies, the compactness of the extra dimensions becomes manifest. Therefore, we descend from the Euclidean manifold $\mathcal{N}^n$ point of view—an approach valid at very high energies $\Lambda$—, to the concrete prescription for a compactified manifold given by the $n$-torus $\underbrace{S^{1}\otimes S^{1}\otimes \cdots \otimes S^{1}}_{n\text{\ factors}}$. However, to make contact with the standard theory, we need to introduce the cyclic group $\mathbb{Z}_{2}$. This allows us to incorporate parity into the compact manifold via the identification $\bar{x} \to -\bar{x}$, thereby leading to a geometry established by the direct product of $n$ orbifolds $\underbrace{S^{1}/\mathbb{Z}_{2}\otimes S^{1}/\mathbb{Z}_{2}\otimes \cdots \otimes S^{1}/\mathbb{Z}_{2}}_{n\text{\ factors}}$. The canonical maps are dictated in part by this geometry.  In this framework, the mass spectrum of the KK excitations is determined by Dirichlet and Neumann boundary conditions~\cite{OPBV}. Consequently, we need to define canonical maps that allow us to descend towards low-energy regimes in accordance with the symmetry-hiding pattern that we have commented in the Introduction. As discussed in~\cite{OPRM}, this program can be started by introducing the canonical mappings directly into the gauge invariant action~(\ref{ea}) and thus go from the perspective ${\rm ISO}(1,3+n) \times {\rm SU}(N,{\mathcal M}^{d})$ to the perspective ${\rm ISO}(1,3) \times {\rm SU}(N,{\mathcal M}^{4})$. In Ref.~\cite{OPBV}, the mappings that allow us to make this transition were implemented at the level of the extended action, which is invariant under classical BRST transformations. The implementation of these canonical transformations leads to the following non-minimal solution of the master equation~\cite{OPBV}:

\begin{eqnarray}
\label{PSE}
S[\Phi,\Phi^*]&=&\int d^4x\, \Biggl \{ {\cal L}^{\rm YM}_{\rm eff}+A^*_{(\underline{0})a\mu}\left({\cal D}^{(\underline{0})ab\mu}C^{(\underline{0})b}-gf^{abc}\sum_{(\underline{m})}A^{(\underline{m})c\mu}C^{(\underline{m})b}  \right)\nonumber \\
&&+\sum_{(\underline{m})}A^*_{(\underline{m}) a\mu}\left(\sum_{(\underline{r})}{\cal D}^{(\underline{mr})ab\mu}C^{(\underline{r})b}-gf^{abc}A^{(\underline{m})c\mu}C^{(\underline{0})b}\right)\nonumber \\
&&+ \sum_{(\underline{m})} A^*_{(\underline{m})a\bar \mu}\left(\sum_{(\underline{r})} {\cal D}^{(\underline{mr})ab}_{\bar \mu}C^{(\underline{r})b}+gf^{abc}A^{(\underline{m}) c}_{\bar \mu}C^{(\underline{0})b} \right)\nonumber \\
&&+ \frac{1}{2}gf^{abc}\Biggl [C^*_{(\underline{0})c}\left(C^{(\underline{0})b}C^{(\underline{0})a}+\sum_{(\underline{m})}C^{(\underline{m})b}C^{(\underline{m})a} \right) \nonumber \\
&& +\sum_{(\underline{m})}C^*_{(\underline{m})c}\left(C^{(\underline{0})b}C^{(\underline{m})a}+C^{(\underline{m})b}C^{(\underline{0})a}+
\sum_{(\underline{nr})}\Delta_{(\underline{mnr})}C^{(\underline{n})b}C^{(\underline{r})a} \right)\Biggr]\nonumber \\
&&+\bar{C}^*_{(\underline{0})a}B^{(\underline{0})a}+\sum_{(\underline{m})}\bar{C}^*_{(\underline{m})a}B^{(\underline{m})a} \Biggr \}\, .
\end{eqnarray}
where ${\cal L}^{\rm YM}_{\rm eff}$ is the original classical Lagrangian, whose gauge and Lorentz structures, along with notation and conventions, have been discussed at length in Ref.~\cite{OPRM}. This is the starting point to introduce a covariant gauge-fixing procedure based on the BFM and thus derive the Barvinsky-Vilkovisky expansion with manifest ${\rm ISO}(1,3) \times {\rm SU}(N,{\mathcal M}^{4})$ symmetry.\\

On the other hand, after using the canonical maps, the fermion functional (\ref{FerFun}) becomes
\begin{equation}
\label{FerFun2}
\Psi=\int d^4x\left[\bar{C}^{(\underline{0})a}\left(f^{(\underline{0})a}+\frac{\xi}{2}B^{(\underline{0})a}\right)+
\sum_{(\underline{m})}\bar{C}^{(\underline{m})a}\left(f^{(\underline{m})a}+\frac{\xi}{2}B^{(\underline{m})a}\right)\right]\, .
\end{equation}

Deriving a gauge-invariant one-loop effective action requires the implementation of a gauge-fixing procedure for the fields  $A^{(\underline{0})a\mu}$  and $A^{(\underline{k})a\mu}$ that preserves covariance under the $SU(N,{\cal M}^4)$ group. One way to achieve this is by using the background field method (BFM)~\cite{BFM}, which allows gauge invariance to be preserved throughout the calculation. The BFM consists of decomposing each field $\Phi^A$ into a classical part, $\bar{\Phi}^A$, and a quantum part, $\phi^A$ (that is, $\Phi^A$ is replaced by $\bar{\Phi}^A+\phi^A $). While a complete study of the theory~\cite{DA,BBHSS} requires all fields to be decomposed, we focus here only on the one-loop contributions to the effective action that depend solely on the standard gauge fields. Accordingly, classical parts for the KK excitations are omitted. Therefore, only the standard fields $A^{(\underline{0})a\mu}$ will decompose into their classical and quantum parts, that is, we will implement the change $A^{(\underline{0})a\mu}=\bar{A}^{(\underline{0})a\mu}+Q^{(\underline{0})a \mu}$ everywhere, being $Q^{(\underline{0})a\mu}$ the quantum part.\\

The change $A^{(\underline{0})a\mu}=\bar{A}^{(\underline{0})a\mu}+Q^{(\underline{0})a\mu}$ leads to the following changes in the extended action (\ref{PSE}):
\begin{eqnarray}
\label{PSEBF}
S[\Phi,\Phi^*]&=&\int d^4x\, \Biggl \{ {\cal L}^{\rm YM}_{\rm eff}\left(\bar{A}^{(\underline{0})}+Q^{(\underline{0})}\right)\nonumber \\ &&+Q^*_{(\underline{0})a\mu}\left({\cal D}^{(\underline{0})ab\mu}\left(\bar{A}^{(\underline{0})}+Q^{(\underline{0})}\right)C^{(\underline{0})b}-gf^{abc}\sum_{(\underline{m})}A^{(\underline{m})c\mu}C^{(\underline{m})b}  \right)\nonumber \\
&&+\sum_{(\underline{m})}A^*_{(\underline{m}) a\mu}\left(\sum_{(\underline{r})}{\cal D}^{(\underline{mr})ab\mu}\left(\bar{A}^{(\underline{0})}+Q^{(\underline{0})}\right)C^{(\underline{r})b}-gf^{abc}A^{(\underline{m})c\mu}C^{(\underline{0})b}\right)\nonumber \\
&&+ \sum_{(\underline{m})} A^*_{(\underline{m})a\bar \mu}\left(\sum_{(\underline{r})} {\cal D}^{(\underline{mr})ab}_{\bar \mu}C^{(\underline{r})b}+gf^{abc}A^{(\underline{m}) c}_{\bar \mu}C^{(\underline{0})b} \right)\nonumber \\
&&+ \frac{1}{2}gf^{abc}\Biggl [C^*_{(\underline{0})c}\left(C^{(\underline{0})b}C^{(\underline{0})a}+\sum_{(\underline{m})}C^{(\underline{m})b}C^{(\underline{m})a} \right) \nonumber \\
&& +\sum_{(\underline{m})}C^*_{(\underline{m})c}\left(C^{(\underline{0})b}C^{(\underline{m})a}+C^{(\underline{m})b}C^{(\underline{0})a}+
\sum_{(\underline{nr})}\Delta_{(\underline{mnr})}C^{(\underline{n})b}C^{(\underline{r})a} \right)\Biggr]\nonumber \\
&&+\bar{C}^*_{(\underline{0})a}B^{(\underline{0})a}+\sum_{(\underline{m})}\bar{C}^*_{(\underline{m})a}B^{(\underline{m})a} \Biggr \}\, ,
\end{eqnarray}
where
\begin{equation}
{\cal D}^{(\underline{0})ab\mu}\left(\bar{A}^{(\underline{0})}+Q^{(\underline{0})}\right)=\bar{{\cal D}}^{(\underline{0})ab\mu}-gf^{abc}Q^{(\underline{0})c\mu} \, .
\end{equation}

In Ref.~\cite{OPBV}, a covariant gauge-fixing procedure was introduced. For the standard quantum gauge fields $Q^{(\underline{0})a}_\mu$, we introduce an ${\rm SU}(N,{\cal M}^4)$-covariant gauge-fixing procedure through the following functions:
\begin{equation}
\label{GFf0}
f^{(\underline{0})a}=\bar{{\cal D}}^{(\underline{0})ab}_\mu Q^{(\underline{0})b\mu}\, ,
\end{equation}
which transforms in the adjoint representation of the group. As for the excited gauge-fixing functions, they are given by:
\begin{equation}
\label{GFfm2}
f^{(\underline{m})a}=\bar{{\cal D}}^{(\underline{0})ab}_\mu A^{(\underline{m})b\mu}-\xi m_{(\underline{m})}A^{(\underline{m})a}_{G}\, ,
\end{equation}
which also transform in the adjoint representation of the standard gauge group. In this expression, $\xi$ is the gauge-fixing parameter.\\

Having defined the gauge-fixing fermion $\Psi$ functional, we can eliminate the antifields from the extended action $S$. The replacement of the antifields leads to the gauge-fixed action $S_\Psi=S[\Phi,\frac{\delta \Psi}{\delta \Phi}]$, which is invariant under the quantum BRST transformations~\cite{BRST}. Once this is done and the auxiliary fields $B^{(\underline{0})a}$ and $B^{(\underline{m})a}$ have been eliminated using the equations of motion, we obtain~\cite{OPBV}:
\begin{equation}
\label{GFA}
S_\Psi=\int d^4x\, \left[ {\cal L}^{\rm YM}_{\rm eff}\left(\bar{A}^{(\underline{0})}+Q^{(\underline{0})}\right)+{\cal L}_{GF}+{\cal L}_{\rm FPG}\right]\, ,
\end{equation}
where ${\cal L}_{GF}$ and ${\cal L}_{\rm FPG}$ are the gauge-fixing and Faddeev-Popov ghost Lagrangians, respectively, which are given by
\begin{equation}
\label{GF}
{\cal L}_{GF}=-\frac{1}{2\xi}f^{(\underline{0})a}f^{(\underline{0})a}-\frac{1}{2\xi}\sum_{(\underline{m})}f^{(\underline{m})a}f^{(\underline{m})a}\, ,
\end{equation}
\begin{eqnarray}
\label{FPG}
{\cal L}_{\rm FPG}&=&-\bar{{\cal D}}^{(\underline{0})ab}_\mu \bar{C}^{(\underline{0})b}\Biggl({\cal D}^{(\underline{0})ab\mu}\left(\bar{A}^{(\underline{0})}+Q^{(\underline{0})}\right)C^{(\underline{0})b}
-gf^{abc}\sum_{(\underline{m})}A^{(\underline{m})c\mu}C^{(\underline{m})b}  \Biggr)\nonumber \\
&&-\sum_{(\underline{m})}\bar{{\cal D}}^{(\underline{0})ab}_\mu \bar{C}^{(\underline{m})b}\left(\sum_{(\underline{r})}{\cal D}^{(\underline{mr})ab\mu}\left(\bar{A}^{(\underline{0})}+Q^{(\underline{0})}\right)C^{(\underline{r})b}-gf^{abc}A^{(\underline{m})c\mu}C^{(\underline{0})b}\right)\nonumber \\
&&+ \sum_{(\underline{m})}\Biggl(\xi m^2_{(\underline{m})} \bar{C}^{(\underline{m})a}C^{(\underline{m})a}+\xi g f^{abc}m_{(\underline{m})}A^{(\underline{m})c}_G\bar{C}^{(\underline{m})a}C^{(\underline{0})b}+\xi p^{(\underline{m})}_{\bar \mu}\sum_{(\underline{rs})}\Delta'_{(\underline{mrs})}
A^{(\underline{s})b}_{\bar \mu}\bar{C}^{(\underline{m})a}C^{(\underline{r})b}
\Biggr)\, .
\end{eqnarray}
We are now ready to derive the effective action.

\section{The one-loop effective action}
\label{EA}The contribution to the effective action $\Gamma[\bar{A}^{(\underline{0})a}_\mu]$ in
 which we are interested is given by the terms quadratic in the quantum fields $Q^{(\underline{0})a}_\mu$, $A^{(\underline{m})a}_\mu$ , $A^{(\underline{m})a}_{\bar \mu}$, $\bar{C}^{(\underline{0})a}\left(C^{(\underline{0})a}\right)$, and $\bar{C}^{(\underline{m})a}\left(C^{(\underline{m})a}\right)$ of the gauge-fixed action (\ref{GFA}). We collect these terms in the following Lagrangian:
\begin{eqnarray}
\label{LQQ}
{\cal L}_{{\rm QQ}}&=&-\frac{g}{2}f^{abc}\bar{F}^{(\underline{0})a}_{\mu \nu}\Bigg[Q^{(\underline{0})b\mu}Q^{(\underline{0})c\nu}+\sum_{(\underline{m})}A^{(\underline{m})b\mu}A^{(\underline{m})c\nu} \Bigg]\nonumber \\
&&-\frac{1}{4}\Bigg[\left(\bar{{\cal D}}^{(\underline{0})ab}_\mu Q^{(\underline{0})b}_\nu -\bar{{\cal D}}^{(\underline{0})ab}_\nu Q^{(\underline{0})b}_\mu \right)
\left(\bar{{\cal D}}^{(\underline{0})ab\mu} Q^{(\underline{0})b\nu} -\bar{{\cal D}}^{(\underline{0})ab\nu} Q^{(\underline{0})b\mu} \right)\nonumber \\
&&+\sum_{(\underline{m})}\left(\bar{{\cal D}}^{(\underline{0})ab}_\mu A^{(\underline{m})b}_\nu -\bar{{\cal D}}^{(\underline{0})ab}_\nu A^{(\underline{m})b}_\mu \right)
\left(\bar{{\cal D}}^{(\underline{0})ab\mu} A^{(\underline{m})b\nu} -\bar{{\cal D}}^{(\underline{0})ab\nu} A^{(\underline{m})b\mu}\right)\Bigg]+\frac{1}{2}m^2_{(\underline{m})}  A^{(\underline{m})a}_\mu  A^{(\underline{m})a\mu}\nonumber \\
&&-\frac{1}{2\xi}\left(\bar{{\cal D}}^{(\underline{0})ab}_\mu Q^{(\underline{0})b\mu}\right)^2-\sum_{(\underline{m})}\frac{1}{2\xi}\left(\bar{{\cal D}}^{(\underline{0})ab}_\mu A^{(\underline{m})b\mu}\right)^2  \nonumber \\
&&+\sum_{(\underline{m})}\frac{1}{2}\left[\left(\bar{{\cal D}}^{(\underline{0})ab}_\mu A^{(\underline{m})b}_G\right)\left(\bar{{\cal D}}^{(\underline{0})ac\mu} A^{(\underline{m})c}_G\right)-\xi m^2_{(\underline{m})}A^{(\underline{m})a}_GA^{(\underline{m})a}_G\right]\nonumber \\
&&+\sum_{(\underline{m})}\frac{1}{2}\left[\left(\bar{{\cal D}}^{(\underline{0})ab}_\mu A^{((\underline{m})b}_{\bar n}\right)\left(\bar{{\cal D}}^{(\underline{0})ac\mu} A^{(\underline{m})c}_{\bar n}\right)- m^2_{(\underline{m})}A^{(\underline{m})a}_{\bar n}A^{(\underline{m})a}_{\bar n}\right]\nonumber \\
&&+\left(\bar{{\cal D}}^{(\underline{0})ab}_\mu \bar{C}^{(\underline{0})b}\right)\left(\bar{{\cal D}}^{(\underline{0})ac\mu} C^{(\underline{0})c}\right)+\sum_{(\underline{m})}\left[\left(\bar{{\cal D}}^{(\underline{0})ab}_\mu \bar{C}^{(\underline{m})b}\right)\left(\bar{{\cal D}}^{(\underline{0})ac\mu} C^{(\underline{m})c}\right)-\xi m^2_{(\underline{m})}\bar{C}^{(\underline{m})a}C^{(\underline{m})a} \right]\, .
\end{eqnarray}
Note that this Lagrangian is manifestly invariant under transformations of the gauge group ${\rm SU}(N,{\cal M}^4)$. Up to surface terms, the above Lagrangian can be written as follows:
\begin{eqnarray}
\label{LQQ2}
{\cal L}_{QQ}&=&-\frac{1}{2}Q^{(\underline{0})a}_\mu {\cal O}^{(\underline{0})\mu \nu}_{ab}(\xi)Q^{(\underline{0})b}_\nu-\frac{1}{2}\sum_{(\underline{m})}A^{(\underline{m})a}_\mu  {\cal O}^{(\underline{m})\mu \nu}_{ab}(\xi)A^{(\underline{m})b}_\nu \nonumber \\
&&-\frac{1}{2}\sum_{(\underline{m})}\left( A^{(\underline{m})a}_G{\cal O}^{(\underline{m})}_{ab}(\xi)A^{(\underline{m})b}_G +
\sum^{n-1}_{\bar n=1}A^{(\underline{m})a}_{\bar n}{\cal O}^{(\underline{m})}_{ab}A^{(\underline{m})b}_{\bar n}  \right)\nonumber \\
&&-\bar{C}^{(\underline{0})a}{\cal O}^{(\underline{0})}_{ab} C^{(\underline{0})b}-\sum_{(\underline{m})}\bar{C}^{(\underline{m})a}{\cal O}^{(\underline{m})}_{ab}(\xi) C^{(\underline{m})b}\, ,
\end{eqnarray}
where
\begin{subequations}
\begin{align}
\label{O1}
{\cal O}^{(\underline{m})\mu \nu}_{ab}(\xi)&={\cal O}^{(\underline{0})\mu \nu}_{ab}(\xi)-m^2_{(\underline{m})}\delta_{ab}g^{\mu \nu}\, , \\
\label{O2}
{\cal O}^{(\underline{m})}_{ab}(\xi)&={\cal O}^{(\underline{0})}_{ab}+\xi m^2_{(\underline{m})}\delta_{ab}\, ,\\
\label{O3}
{\cal O}^{(\underline{m})}_{ab}&={\cal O}^{(\underline{0})}_{ab}+ m^2_{(\underline{m})}\delta_{ab}\, ,
\end{align}
\end{subequations}
with
\begin{subequations}
\begin{align}
\label{O11}
{\cal O}^{(\underline{0})\mu \nu}_{ab}(\xi)&=g(\bar{F}^{(\underline{0}) \rho \sigma}{\cal J}_{\rho \sigma})^{\mu \nu}_{ab}-\left( \bar{D}^{(\underline{0})2}\right)_{ab}g^{\mu \nu}+\left(1-\frac{1}{\xi} \right)
\left(\bar{D}^{(\underline{0})\mu} \bar{D}^{(\underline{0})\nu} \right)_{ab}\, ,\\
\label{O21}
{\cal O}^{(\underline{0})}_{ab}&=\left( \bar{D}^{(\underline{0})2}\right)_{ab}\, .
\end{align}
\end{subequations}
In Eq.~(\ref{O11}), we have used the generators ${\cal J}^{\rho \sigma}$ of ${\rm SO}(1,3)$ in the vector representation, which are given by
\begin{equation}
\label{LG}
\left({\cal J}^{\rho \sigma}\right)_{\mu \nu}=i\left(\delta^\rho_\mu \delta^\sigma_\nu-\delta^\sigma_\mu \delta^\rho_\nu\right)\, ,
\end{equation}
to write
\begin{equation}
f_{abc}\bar{F}^{(\underline{0})c\mu \nu}=\frac{1}{2}(\bar{F}^{(\underline{0})\rho \sigma}{\cal J}_{\rho \sigma})^{\mu \nu}_{ab}\, ,
\end{equation}
where $\bar{F}^{(\underline{0})\rho \sigma}=t^c_A \bar{F}^{(\underline{0})c\rho \sigma}$, with $t^c_A$ the generators of ${\rm SU}(N,{\cal M}^4)$ in the adjoint representation. Note that all quantum fields are given in this representation, so the covariant derivative appearing in the above expressions is $\bar{D}^{(\underline{0})ab}_{\mu}=(\partial_\mu -ig t^c_A \bar{A}^{(\underline{0})c}_\mu)^{ab}=\delta^{ab}\partial_\mu -gf^{abc}\bar{A}^{(\underline{0})c}_\mu$. \\

In this framework, the kinetic operator featuring the non-minimal product of covariant derivatives, $\bar{D}^{(\underline{0})\mu }\bar{D}^{(\underline{0})\nu }$, given in (\ref{O11}) is classified as a non-minimal because it cannot be written in the form of a Laplace-type operator. This non-diagonal structure complicates direct functional determinant evaluations via standard heat kernel techniques. Nonetheless imposing the Feynman-t'Hooft gauge condition ($\xi = 1$), the non-minimal $\bar{D}^{(\underline{0})\mu }\bar{D}^{(\underline{0})\nu }$ term is removed. This reduction maps the principal symbol of the differential operator into a minimal configuration, $\left( \bar{D}^{(\underline{0})2}\right)g^{\mu \nu}$, enabling the straightforward application of standard Barvinsky-Vilkovisky expansion.\\

Dropping terms linear in the quantum fields, the one-loop effective action is given by
\begin{eqnarray}
\label{EFA1}
e^{i\Gamma[\bar{A}^{(\underline{0})a}_\mu]}&=&\int \prod_{\mu,a,\bar n}DQ^{(\underline{0})a}_\mu D\bar{C}^{(\underline{0})a}DC^{(\underline{0})a}\prod_{(\underline{m})}DA^{(\underline{m})a}_\mu D\bar{C}^{(\underline{m})a}DC^{(\underline{m})a} DA^{(\underline{m})a}_G
DA^{(\underline{m})a}_{\bar n} \nonumber \\
&&\times \exp{i\int d^4x \left\{-\frac{1}{4}\bar{F}^{(\underline{0})a}_{\mu \nu}\bar{F}^{(\underline{0})a\mu \nu}+{\cal L}^{d>4}\left(\bar{F}^{(\underline{0})}, \bar{{\cal D}}^{(\underline{0})}\bar{F}^{(\underline{0})}\right)+{\cal L}_{QQ}+{\cal L}_{c.t.} \right\} }\, ,
\end{eqnarray}
which can be expressed in terms of functional determinants as follows:
\begin{eqnarray}
\label{EFA2}
e^{i\Gamma[\bar{A}^{(\underline{0})a}_\mu]}&=&\exp{i\int d^4x \left\{-\frac{1}{4}\bar{F}^{(\underline{0})a}_{\mu \nu}\bar{F}^{(\underline{0})a\mu \nu}+{\cal L}^{d>4}\left(\bar{F}^{(\underline{0})}, \bar{{\cal D}}^{(\underline{0})}\bar{F}^{(\underline{0})}\right)+{\cal L}_{c.t.} \right\} }\nonumber \\
&&\times \left(Det \, {\cal O}^{(\underline{0})}_{A,1}\right)^{-\frac{1}{2}} \left(Det \, {\cal O}^{(\underline{0})}_{A,0}\right)^{+1}\prod_{(\underline{m})} \left(Det \, {\cal O}^{(\underline{m})}_{A,1}\right)^{-\frac{1}{2}}\left(Det \, {\cal O}^{(\underline{m})}_{A,0}\right)^{+1}\left(Det \, {\cal O}^{(\underline{m})}_{A,0}\right)^{-\frac{1}{2}}\nonumber \\
&&\times \prod_{\bar n}\left(Det \, {\cal O}^{(\underline{m})}_{A,0}\right)^{-\frac{1}{2}}\, .
\end{eqnarray}
Let us now clarify our notation. In the operators ${\cal O}_{r,j}$, $r$ and $j$ denote the representations of the groups ${\rm SU}(N,{\cal M}^4)$ and ${\rm SO}(1,3)$, respectively. In all cases, $r=A$ (the adjoint representation), while the spin $j$ can be $1$ or $0$. The statistics of the fields are indicated by the sign of the exponent of the functional determinants. Note that in the Feynman-'t Hooft gauge, the operators associated with the pseudo-Goldstone bosons $A^{(\underline{m})a}_G$, the ghost fields $\bar{C}^{(\underline{m})a}(C^{(\underline{m})a})$, and the physical scalars $A^{(\underline{m})a}_{\bar n}$ coincide, which considerably simplifies the analysis. On the other hand  in the effective action (\ref{EFA2}), in addition to the usual Yang-Mills term— now written in terms of the background curvatures —, we have introduced the term ${\cal L}^{d>4}\left(\bar{F}^{(\underline{0})}, \bar{{\cal D}}^{(\underline{0})}\bar{F}^{(\underline{0})}\right)$. This term contains interactions of dimension higher than four, which arise, after compactification, from interactions of dimension higher  than $4+n$. As already mentioned, these types of interactions are suppressed by inverse powers of the $\Lambda$ energy scale. Later we will discuss the role that this term plays as well as the structure of the counterterm ${\cal L}_{c.t.}$. For the moment, let us focus on the general structure of functional determinants. Solving these functional determinants is not a trivial task; therefore, it is essential to use a powerful method, such as the heat kernel technique~\cite{HK, HKD,BVExpansion,Codello}.\\

Taking the logarithm in (\ref{EFA2}), using the fact that in the Feynman-'t Hooft gauge all the functional determinants associated with spin-0 fields are identical, and using the identity $\log Det{\cal O}=\operatorname{Tr}\log{\cal O}$, the effective action can be written as follows:
\begin{eqnarray}
\label{EFA3}
\Gamma[\bar{A}^{(\underline{0})a}_\mu]&=&\int d^4x \left\{-\frac{1}{4}\bar{F}^{(\underline{0})a}_{\mu \nu}\bar{F}^{(\underline{0})a\mu \nu}+{\cal L}^{d>4}\left(\bar{F}^{(\underline{0})}, \bar{{\cal D}}^{(\underline{0})}\bar{F}^{(\underline{0})}\right)+{\cal L}_{c.t.} \right\}\nonumber \\
&&+\frac{i}{2}\left\{ \operatorname{Tr}\log{\cal O}^{(\underline{0})}_{A,1}-2 \operatorname{Tr}\log{\cal O}^{(\underline{0})}_{A,0}+\sum_{(\underline{k})}\left[\operatorname{Tr}\log{\cal O}^{(\underline{k})}_{A,1}
+(n-2)\operatorname{Tr}\log{\cal O}^{(\underline{k})}_{A,0}  \right] \right\} \, .
\end{eqnarray}
In the above  expressions, the symbol $\operatorname{Tr}$ will be used to encapsulate the notation of the three types of traces involved: namely, two discrete ones associated with the representation spaces of the groups ${\rm SU}(N,{\cal M}^4)$ and ${\rm SO}(1,3)$, which will be collectively denoted by $\operatorname{tr}$, and a continuous trace associated with the spacetime points. Note that ${\cal O}^{(\underline{k})}_{A,s}={\cal O}^{(\underline{0})}_{A,s}+m^2_{(\underline{k})}$ and that ${\cal O}^{(\underline{0}), (\underline{k})}_{A,1}={\cal O}^{(\underline{0}), (\underline{k})}_{A,0}+\bar{V}^{(\underline{0})}$, with $\bar{V}^{(\underline{0})}=g\left(\bar{F}^{(\underline{0})\rho \sigma}{\cal J}_{\rho \sigma}\right)$. Therefore, our task boils down to calculating the functional determinant of operators of the form:
\begin{subequations}
\begin{align}
\label{SC1}
\Delta^{(\underline{0})}_{A,1}&=-\bar{D}^{(\underline{0})2}+\bar{V}^{(\underline{0})}\, ,\\
\label{SC0}
\Delta^{(\underline{0})}_{A,0}&=-\bar{D}^{(\underline{0})2}\, ,
\end{align}
\end{subequations}
for the standard contribution, where the term (\ref{SC0}) corresponds to the ghost contribution. On the other hand, the KK contribution is given by the functional determinants of the following operators:
\begin{subequations}
\begin{align}
\label{KKC1}
\Delta^{(\underline{k})}_{A,1}&=-\bar{D}^{(\underline{0})2}+m^2_{(\underline{k})}+\bar{V}^{(\underline{0})}\, ,\\
\label{KKC0}
\Delta^{(\underline{k})}_{A,0}&=-\bar{D}^{(\underline{0})2}+ m^2_{(\underline{k})}\, .
\end{align}
\end{subequations}

We now proceed to calculate the functional determinant using the heat kernel technique.  To lighten the notation, we will temporarily use $D_\mu$ instead of $\bar{D}^{(\underline{0})}_\mu$ and $U$ instead of the endomorphism or potential $\bar{V}^{(\underline{0})}$. In $d$-dimensions, for generic Laplace-type operator $\Delta=-D^2+m^2 +U$, we can write:
\begin{equation}
\operatorname{Tr}\log \Delta=-\int^\infty_0\frac{ds}{s}\operatorname{Tr}K^s\, ,
\end{equation}
where
\begin{equation}
\operatorname{Tr}K^s=\operatorname{tr}\int d^dx \bra{x} e^{-s\Delta} \ket{x}\, ,
\end{equation}
is the trace of the heat kernel $K^s=e^{-s\Delta}$. Following Barvinsky-Vilkovisky~\cite{BVExpansion}, the most general non-local expansion of the trace of the heat kernel's $K^s$ trace up to third order in the general curvatures $U$ and $\Omega_{\mu \nu}$ is
\begin{eqnarray}
\label{BVE1}
\operatorname{Tr}K^s&=&(\mu^2)^{2-\frac{d}{2}}\, \frac{e^{-m^2s}}{(4\pi s)^{\frac{d}{2}}}\int d^dx \operatorname{tr} \mathbb{I}\bigg\lbrace 1+sU+s^2\left[Uf_{U^2}(-\Box,s)U+\Omega_{\mu \nu}f_{\Omega^2}(-\Box,s)\Omega^{\mu \nu} \right]\nonumber \\
&&+s^3\left[f_{U^3}(\Delta_{123},s)U_1U_2U_3+f_{U\Omega^2}(\Delta_{123},s)U_1\Omega_{2\mu \nu}\Omega_3^{\mu \nu} +f_{\Omega^3}(\Delta_{123},s)\Omega_{1\mu \nu }\Omega_2^{\rho \nu}\Omega^\mu_{3 \rho}  \right]+\cdots \bigg\rbrace\, , 
\end{eqnarray}
where the various non-local form factors $f_i(\Delta_{123},s)=f_i(-\Box_1,-\Box_2,-\Box_3,s)$ are well known~\cite{BVExpansion}. In the context of a Yang-Mills theory in flat spacetime, the curvatures defining the expansion (\ref{BVE1}) are given by $U=g(F^{\sigma \rho }{\cal J}_{\sigma \rho})$ and $\Omega_{\mu \nu}=[D_\mu, D_\nu]=-ig F_{\mu \nu}$. Note that in (\ref{BVE1}) we have introduced the scale $\mu$ of dimensional regularization. Furthermore, in flat space, the term $U_1 \Omega_{2\mu \nu}\Omega^{\mu \nu}_3$ vanishes because it is proportional to the traceless Lorentz generator $J_{\sigma \rho }$. In addition, in a gauge theory, the term proportional to \(U\) is also absent. Consequently, we will omit them from now on. On the other hand, it is worth noting that the integral with respect to $s$ introduces a global damping factor, $e^{-sm^2}$, which suppresses infrared divergences. This damping factor arises only when massive particles circulate in the loop. Its presence as a global factor stems from the fact that the mass terms commute with all the operators present in the kernel. In our case, the standard contribution—which arises from massless particles—leads to an expression (\ref{BVE1}) lacking this damping factor; consequently, it is affected by IR divergences in the low-energy regime. In contrast, the KK contributions exhibit good behavior at low energies, given the presence of the compactification scale $R^{-1}$.\\

The non-local form factors of second order are expressed in terms of Feynman-type integrals as follows: 
\begin{subequations}
\begin{align}
\label{FFU2}
f_{U^2}(-\Box,s)&=\frac{1}{2}\int^1_0 d\alpha e^{-[\alpha (1-\alpha)(-\Box)]s} \, , \\
\label{FFF2}
f_{\Omega^2}(-\Box,s)&=\frac{1}{4}\int^1_0 d\alpha \left(1-2\alpha\right)^2 e^{-[\alpha  (1-\alpha)(-\Box)]s}\, , 
\end{align}
\end{subequations}
where $-\Box=D_\mu D^\mu$. In the form factors $f_i(-\Box_1,-\Box_2,-\Box_3,s)$, the subscripts 1, 2, and 3 on the operator $\Box$ indicate the specific curvature $U_{i}$ or $\Omega_{i\mu \nu }$ upon which they act. These non-local form factors are given by expressions similar to those of the second order, but we will set them all to a numerical factor, since this approximation is sufficient to reproduce the local limit encoded in the Seeley-DeWitt coefficient $a_3(x)$.\\

\subsection{The local limit}
\label{LL}
From now on, we return to our original notation: that is, the background fields $\bar{A}^{(\underline{0})a}_\mu$, $\bar{D}^{(\underline{0})}_\mu$, the KK masses $m_{(\underline{k})}$, etc. So, the trace of the heat kernel is given by:
\begin{equation}
\label{THK}
\operatorname{Tr} K^s=\sum_{j=0,1}\left(K^{(\underline{0})}_j+\sum_{(\underline{k})}K^{(\underline{k})}_j\right)\, .
\end{equation}
In the local limit ($s \to 0$), we recover the Schwinger-DeWitt expansion. In this limit, the second-order non-local form factors can be expanded as a Taylor series in powers of $(-\bar{\Box})s$, yielding local interactions of the form $s(DF)^2$, $s^2(DDF)^2$, etc. Here, we retain terms only up to the first order in $s$.
\begin{subequations}
\begin{align}
\label{AFU2}
f_{U^2}(-\bar{\Box},s)&=\frac{1}{2}-\frac{1}{12}(-\bar{\Box} s)\, ,\\
\label{AFF2}
f_{\Omega^2}(-\bar{\Box},s)&=\frac{1}{12}-\frac{1}{120}(-\bar{\Box} s) \, ,
\end{align}
\end{subequations}
where $-\bar{\Box}=\bar{D}^{(\underline{0})2}$. A similar treatment can be applied to the third-order non-local form factors; however, in this case, we will restrict our analysis to the zeroth-order term in $s$: $f_{U^3}=\frac{1}{2}$ and $f_{\Omega^3}=\frac{1}{120}$.\\

After substituting (\ref{AFU2}) and (\ref{AFF2}) into the combination of (\ref{THK}) and (\ref{BVE1}) and performing integration by parts, we obtain the following expression for the heat kernel trace:
\begin{eqnarray}
\label{BVE2}
\operatorname{Tr}K^s&=&\int d^dx\frac{i(4\pi \mu^2)^{2-\frac{d}{2}}}{16\pi^2} \Bigg\lbrace \frac{e^{-m^2_{(\underline{0})}s}}{s^{\frac{d}{2}}}\operatorname{tr} \bigg\lbrace \mathbb{I}_L\otimes \mathbb{I}_{adj} +s^2\left[\frac{1}{2}\bar{V}^{(\underline{0})2}+\frac{1}{12}\left(\mathbb{I}_L-2\right) \bar{\Omega}^{(\underline{0})}_{\mu \nu}\bar{\Omega}^{(\underline{0})\mu \nu} \right] \nonumber \\
&&+s^3\left[\frac{1}{2}\bar{V}^{(\underline{0})3}+\frac{1}{120}\left(\mathbb{I}_L-2\right) \bar{\Omega}^{(\underline{0})}_{\mu \nu}\bar{\Omega}^{(\underline{0})\nu \rho}\bar{\Omega}^{(\underline{0})\mu}_\rho+\frac{1}{12}\left(\bar{D}^{(\underline{0})}_\lambda \bar{V}^{(\underline{0})}\right) \left(\bar{D}^{(\underline{0})^\lambda} \bar{V}^{(\underline{0})}\right) \right. \nonumber \\
&&+ \left. \frac{1}{120}(\mathbb{I}_L-2)\left(\bar{D}^{(\underline{0})}_\lambda \bar{\Omega}^{(\underline{0})}_{\mu \nu}\right)
\left(\bar{D}^{(\underline{0})\lambda} \bar{\Omega}^{(\underline{0})\mu \nu} \right) \right]+\cdots \bigg\rbrace \nonumber \\
&&+\sum_{(\underline{k})} \frac{e^{-m^2_{(\underline{k})}s}}{s^{\frac{d}{2}}}\operatorname{tr} \bigg\lbrace \mathbb{I}_L\otimes \mathbb{I}_{adj} +s^2\left[\frac{1}{2}\bar{V}^{(\underline{0})2}+\frac{1}{12}\left(\mathbb{I}_L+n-2\right) \bar{\Omega}^{(\underline{0})}_{\mu \nu}\bar{\Omega}^{(\underline{0})\mu \nu} \right] \nonumber \\
&&+s^3\left[\frac{1}{2}\bar{V}^{(\underline{0})3}+\frac{1}{120}\left(\mathbb{I}_L+n-2\right) \bar{\Omega}^{(\underline{0})}_{\mu \nu}\bar{\Omega}^{(\underline{0})\nu \rho}\bar{\Omega}^{(\underline{0})\mu}_\rho+\frac{1}{12}\left(\bar{D}^{(\underline{0})}_\lambda \bar{V}^{(\underline{0})}\right) \left(\bar{D}^{(\underline{0})^\lambda} \bar{V}^{(\underline{0})}\right) \right. \nonumber \\
&&+ \left. \frac{1}{120}(\mathbb{I}_L+n-2)\left(\bar{D}^{(\underline{0})}_\lambda \bar{\Omega}^{(\underline{0})}_{\mu \nu}\right)
\left(\bar{D}^{(\underline{0})\lambda} \bar{\Omega}^{(\underline{0})\mu \nu} \right) \right]+\cdots \bigg\rbrace \Bigg\rbrace \,.
\end{eqnarray}
This is the local Schwinger-DeWitt expansion up to third order in the Seeley-DeWitt coefficients $a_{\textbf{n}}(x)$. These multiply the respective factors $s^{\textbf{n}}$ of the series (\ref{BVE2}). It should be kept in mind that the zero-mode mass $m_{(\underline{0})}$ is zero; however, we will use this fictitious scale to control IR divergences. In the above expression, we have explicitly introduced the identity operators for spacetime and the adjoint space of the $SU(N)$ group, in order not to confuse the spin-1 and spin-0 contributions. It is important to note that in the case of the KK contributions, besides the ghost contributions, there are $n$ spin-0 contributions arising from the  $n-1$ physical scalars, $A^{(\underline{k})}_{\bar{n}}$, and the pseudo-Goldstone boson, $A^{(\underline{k})}_G$.  UV divergences arise at the lower limit ($s=0$) of the integral, whereas IR divergences appear at the upper limit $s = \infty$. It should be noted that $s$ has units of inverse mass squared.\\

The  one-loop contribution to the effective action is given by
\begin{equation}
\label{BVE3}
\Gamma_{loop}[A^a_\mu]=-\frac{i}{2}\int^\infty_0\frac{ds}{s}\operatorname{Tr}K^s \, ,
\end{equation}
which, written in terms of the Seeley-DeWitt coefficients $a_{\textbf{n}}(x)$, becomes 
\begin{equation}
\label{BVE6}
\Gamma_{loop}[\bar{A}^{(\underline{0})a}_\mu]=\int d^d x\left(4\pi \mu^2\right)^{\frac{\epsilon}{2}}\sum_{\textbf{n}=0}^\infty \Gamma\left(\textbf{n}-2+\frac{\epsilon}{2}\right)\left[ \left(m^2_{(\underline{0})}\right)^{-(\textbf{n}-2+\frac{\epsilon}{2})}a^{\mathbf{s}}_{\textbf{n}}(x)
+\sum_{(\underline{k})}\left(m^2_{(\underline{k})}\right)^{-(\textbf{n}-2+\frac{\epsilon}{2})}
a^{\mathbf{kk}}_{\textbf{n}}(x) \right]\, .
\end{equation}
where $\epsilon=4-d$, while $a^{\mathbf{s}}_{\textbf{n}}(x)$ and $a^{\mathbf{kk}}_{\textbf{n}}(x)$ represent the Seeley-DeWitt coefficients arising from standard and KK contributions, respectively\footnote{ Note that we have used a bold letter $\textbf{n}$ to avoid confusion with $n$, which denotes the number of extra dimensions.}. \\

In four dimensions, the Seeley-DeWitt coefficients $a_\textbf{n}$ possess a mass dimension of $2\textbf{n}$. Within the framework of dimensional regularization, these coefficients determine the structure of ultraviolet divergences through their coupling with the poles of the Gamma function, $\Gamma(\textbf{n}-2+\frac{\epsilon}{2})$. Specifically, the dimensionless coefficient $a_0$ is associated with the pole of $\Gamma(-2+\frac{\epsilon}{2})$, governing the quartic divergences of the zero-point energy and the renormalization of the vacuum energy density. The coefficient $a_1$, with mass dimension 2, is linked to the pole of $\Gamma(-1+\frac{\epsilon}{2})$ and accounts for quadratic divergences related to mass renormalization. The critical coefficient $a_2$, with mass dimension 4, couples with the simple pole $\Gamma(\frac{\epsilon}{2})\sim \frac{2}{\epsilon}$ to define logarithmic divergences, vacuum polarization, and the renormalization of coupling constants. The coefficient $a_3$, with mass dimension 6, corresponds to the finite $\Gamma(1+\frac{\epsilon}{2})$ term as $\epsilon \to 0$, representing higher-order interactions of the form $\left(DF\right)^2$ and $F^3$.\\

Let us emphasize the physical content of the Seeley-DeWitt coefficients. For $\textbf{n} \geq 3$, the factors multiplying $a_\textbf{n}(x)$ vanish at the lower limit but diverge at the upper limit of the integral with respect to $s$. Divergences near $s \to 0$ reflect short-distance effects in the high-energy UV regime, whereas those at large $s$ govern the low-energy IR regime. It should be noted, however, that the factor multiplying the coefficient $a_2(x)$ plays a fundamental role in the Schwinger-DeWitt expansion, as it diverges at both limits of the integral with respect to $s$; this implies that the term in question is sensitive to both the UV and IR regimes. Actually, in a massless theory, the coefficient $a_0$ is linked to both UV and IR divergences, but in dimensional regularization these cancel each other out, as they arise from a scaleless  integral. So there is no contribution to the vacuum energy density. However, as will be shown later, the case of KK contributions presents a completely different scenario. To be precise, regarding ultraviolet divergences, these are linked solely to the Seeley-DeWitt coefficients $a_0$, $a_1(x)$ (this coefficient always vanishes in a gauge theory), and $a_2(x)$, whereas in a massless theory the Schwinger-DeWitt series is beset by infrared divergences. However, if the theory includes massive particles circulating in the loop, the higher-order Seeley–DeWitt coefficients become physically relevant. This is because the integral over $s$ incorporates a global damping factor, $e^{-sm^{2}}$, which suppresses the IR divergences. In a massless theory, the damping factor $e^{-m^{2}s}$ can be employed with a fictitious mass \(m\) acting as an infrared regulator. In the case of the quartic divergence of the Seeley-DeWitt coefficient $a_{0}$, one can set $m=0$ directly; this mimics the behavior of the Passarino-Veltman scalar function $A_0(m^2)$, which vanishes at $m=0$. We shall employ this property when evaluating the standard zero-mode contributions.\\

In terms of the gauge curvature $\bar{F}^a_{\mu \nu}$ and the endomorphism $\bar{V}^{(\underline{0})}=g(\bar{F}^{(\underline{0})\alpha \beta}{\cal J}_{\alpha \beta})$, the first non-zero Seeley-DeWitt coefficients can be written as follows:
\begin{subequations}
\begin{align}
\label{SDWC0}
a^{\mathbf{s}}_0&=\frac{1}{32\pi^2}d(N^2-1)\, , \\
\label{SDWC2}
a^{\mathbf{s}}_2(x)&=\frac{g^2}{16\pi^2}N\left(\frac{26-d}{6}\right)\, \frac{1}{4}F^a_{\mu \nu}F^{a\mu \nu}\, ,\\
\label{SDWC3}
a^{\mathbf{s}}_3(x)&=\frac{g^3}{16\pi^2}N\left(\frac{482-d}{480}\right)f^{abc}F^a_{\mu \nu}F^{b\nu \rho}F^{c\mu}_\rho+\frac{g^2}{16\pi^2}N\left(\frac{22-d}{240}\right)(D_\lambda F_{\mu \nu})^a (D^\lambda F^{\mu \nu})^a\, ,
\end{align}
\end{subequations}
\begin{subequations}
\begin{align}
\label{KKDWC0}
a^{\mathbf{kk}}_0&=\frac{1}{32\pi^2}d(N^2-1)\, , \\
\label{KKDWC2}
a^{\mathbf{kk}}_2(x)&=\frac{g^2}{16\pi^2}N\left(\frac{26-n-d}{6}\right)\, \frac{1}{4}F^a_{\mu \nu}F^{a\mu \nu}\, ,\\
\label{KKDWC3}
a^{\mathbf{kk}}_3(x)&=\frac{g^3}{16\pi^2}N\left(\frac{482-n-d}{480}\right)f^{abc}F^a_{\mu \nu}F^{b\nu \rho}F^{c\mu}_\rho+\frac{g^2}{16\pi^2}N\left(\frac{22-n-d}{240}\right)(D_\lambda F_{\mu \nu})^a (D^\lambda F^{\mu \nu})^a\, ,
\end{align}
\end{subequations}
where $(D_\lambda F_{\mu \nu})^a= (\delta^{ab}\partial_\lambda-gf^{abc}A^c_\mu) F^b_{\mu \nu}$. Note that the factor $\frac{1}{2}$, together with the loop factor $\frac{1}{16\pi^2}$—which appear as overall factors in (\ref{BVE3})—have been incorporated into the definitions of the Seeley-DeWitt coefficients. It is worth noting that the Seeley-DeWitt coefficients induced by the KK excitations, $a^{\textbf{kk}}_{\textbf{n}}(x)$, differ from the standard contributions, $a^{\textbf{s}}_{\textbf{n}}(x)$, only by a numerical factor. The reason for this is that both standard and KK interactions are generated by the same Lie group: while $SU(N,{\cal M}^{ 4})$ and $SU(N,{\cal M}^{ 4+n})$ differ as gauge groups, they coincide as Lie groups.\\

We begin by analyzing the standard one-loop contribution to the effective action. This contribution stems from the quantum fluctuations of the zero-mode fields $Q_{\mu }^{(\underline{0})a}$ and the corresponding ghost fields $\bar{C}^{(\underline{0})a}$ and $C^{(\underline{0})a}$. As previously mentioned, the divergent contribution associated with $a^{\textbf{s}}_0$ vanishes in dimensional regularization, since it arises from a scaleless integral. The integral possesses both UV and IR divergences, which cancel each other out. This is equivalent to setting our regulator $m_{(\underline{0})}$ to zero. On the other hand, the $a^{\textbf{s}}_1(x)$ coefficient vanishes; specifically, the vanishing of $a^{\textbf{s}}_1(x)$ is a requirement of gauge invariance, which is consistently satisfied by the traceless condition $\operatorname{tr}[\bar{V}^{(\underline{0})}]=0$. The leading quantum corrections then arise from $a_2$, which governs the renormalization of the gauge coupling. In this case, we have
\begin{equation}
\left(\frac{m^2_{(\underline{0})}}{4 \pi \mu^2 }\right)^{-\frac{\epsilon}{2}}\Gamma\left(\frac{\epsilon}{2}\right)a^{\textbf{s}}_2(x)=\left[\Delta_\epsilon-\log\left(\frac{m^2_{(\underline{0})}}{\mu^2}
\right)\right]a^{\textbf{s}}_2(x)\, 
\end{equation}
where $\Delta_\epsilon \equiv \frac{2}{\epsilon}-\gamma_E+\log(4\pi)$. Apart from the pole in $\epsilon\to 0$, this expression shows the presence of a IR divergence in the limit $m_{(\underline{0})}\to 0$.  The contributions to the Seeley-DeWitt coefficients $a^{\textbf{s}}_{\textbf{n}}(x)$ for $\textbf{n}>2$ remain formally non-zero and consist of higher-dimensional invariants, such as $\operatorname{tr}[\bar{F}^{(\underline{0})3}]$ or $\operatorname{tr}[\left(\bar{D}^{(\underline{0})}\bar{F}^{(\underline{0})}\right)^2]$. However, the local expansion of the effective action encounters a fundamental limitation in the absence of a physical mass. The $a^{\textbf{s}}_{\textbf{n}}(x)$ coefficients with $\textbf{n}>2$ lead to severe IR divergences as  $m_{(\underline{0})}\to 0$. This indicates that for massless fields, the quantum corrections are inherently non-local, and a simple local power series in $a^{\textbf{s}}_{\textbf{n}}(x)$ fails to converge. Physically, this means that the higher-order dynamics of massless gauge fields cannot be described solely by local terms but require a fully non-local treatment through the appropriate use of the non-local form factors $f_i(-\Box_1,-\Box_2,-\Box_2,s)$ mentioned earlier~\cite{BVExpansion, Codello}.\\

Conversely, for massive gauge fields such as the KK excitations $A^{(\underline{k})}$, the $a_\textbf{n}$- expansion is controlled by the KK masses $m_{(\underline{k})}$. Here, the contribution of $a_0$ to the effective action becomes non-vanishing, but there is no contribution from $a_1$, since this coefficient vanishes as a consequence of gauge invariance. In this scenario, the contribution to the effective action is naturally expressed as a series in powers of the physical mass, as shown in (\ref{BVE6}). The mass $m_{(\underline{k})}$ or, more precisely, the compactification scale $R^{-1}$, acts as a physical regulator that dictates the decoupling of these heavy degrees of freedom at low energies. In contrast with the massless case,  the contributions of these heavy fields lead to gauge invariant and local coefficients $a_\textbf{n}$ for $\textbf{n}>2$. This is an interesting aspect that we will analyze carefully later.\\

We now explore the physical implications of the infinite sums over KK excitations. Using the explicit form of the infinite sums $\sum_{(\underline{k})}$, defined in~\cite{OPRM}, we can write
\begin{equation}
\label{HEF}
\left(\frac{1}{4\pi \mu^2}\right)^{-\frac{\epsilon}{2}}\sum_{(\underline{k})}\left(m^2_{(\underline{k})}\right)^{-\left(\mathbf{n}-2+\frac{\epsilon}{2}\right)}=
\left(R^{-2}\right)^{-(\mathbf{n}-2)}\left(\frac{R^{-2}}{4\pi \mu^2}\right)^{-\frac{\epsilon}{2}}\sum^n_{l=1}\begin{pmatrix} n \\ l\end{pmatrix}E^{0}_l\left(\mathbf{n}-2+\frac{\epsilon}{2}\right)\, ,
\end{equation}
where $E^{0}_l(s)$ is the $l$-dimensional Epstein function~\cite{EZF1,EZF2}. The inhomogeneous $l$-dimensional Epstein function is defined as
\begin{equation}
E^{c^2}_l(s)=\sum^\infty_{(k_1,\cdots,k_l)=1}\frac{1}{\left(k^2_1+\cdots+k^2_l+c^2\right)^s}\, .
\end{equation}
In Fourier space, $c^2$ depends on the external momentum, leading to non-local effects~\cite{PRDYM,JPGHIGGS}. In our case, however, the Seeley-DeWitt coefficients are independent of the external momentum ($c^2=0$), resulting in the homogeneous Epstein function introduced in (\ref{HEF}). As shown below, this considerably simplifies the analysis. In the above expression,
\begin{equation}
\begin{pmatrix} n \\ l\end{pmatrix}=\frac{n!}{l!(n-l)!}\, ,
\end{equation}
is the binomial coefficient.\\

In terms of homogeneous Epstein functions, the one-loop contribution to the effective action~(\ref{BVE6}) becomes
\begin{eqnarray}
\label{EA2}
\Gamma_{loop}[\bar{A}^{(\underline{0})a}_\mu]&=&\int d^d x\sum^\infty_{\mathbf{n}=0}\Bigg[ \left(\frac{1}{4\pi \mu^2}\right)^{-\frac{\epsilon}{2}}\left(m^2_{(\underline{0})}\right)^{-\left(\mathbf{n}-2+\frac{\epsilon}{2}\right)}\Gamma\left(\mathbf{n}-2+\frac{\epsilon}{2}\right)a^{\mathbf{s}}_{\mathbf{n}}(x)\nonumber \\
&&+ \left(R^{-2}\right)^{-(\mathbf{n}-2)}\left(\frac{R^{-2}}{4\pi \mu^2}\right)^{-\frac{\epsilon}{2}}\sum^n_{l=1}\begin{pmatrix} n \\ l\end{pmatrix}\Gamma\left(\mathbf{n}-2+\frac{\epsilon}{2}\right) E^{0}_l\left(\mathbf{n}-2+\frac{\epsilon}{2}\right)a^{\mathbf{kk}}_{\mathbf{n}}(x)\Bigg]
\, .
\end{eqnarray}

An important result~\cite{EZF2} consists in expressing the $l$-dimensional Epstein function in terms of the one-dimensional Epstein function as:
\begin{equation}
\label{REFl}
E^{c^2}_l(s)=\frac{(-1)^{l-1}}{2^{l-1}}\sum^{l-1}_{p=0}\begin{pmatrix} l-1 \\ p\end{pmatrix}(-1)^p \pi^{\frac{p}{2}}\frac{\Gamma\left(s-\frac{p}{2}\right)}{\Gamma(s)}
E^{c^2}_1\left(s-\frac{p}{2}\right)\, .
\end{equation}
The reduction of the one-dimensional Epstein function to the Riemann zeta function is achieved through the following power series in $c^2$~\cite{EZF3},
\begin{equation}
\label{REF1}
E^{c^2}_1(s)=\sum^\infty_{k=0}\frac{(-1)^k}{k!}\frac{\Gamma(k+s)}{\Gamma(s)}\zeta(2k+2s)c^{2k}\, ,
\end{equation}
where the Riemann zeta function is defined as:
\begin{equation}
\zeta(s)=\sum^\infty_{k=1}\frac{1}{k^s}\, ,
\end{equation}
which has a simple pole at $s=1$.\\

In the present case, the relations given in Eqs. (\ref{REFl}) and (\ref{REF1}) collapse into a remarkably simple form:
\begin{subequations}
\begin{align}
E^{0}_1(s)&=\zeta(2s)\, ,\\
\label{E0Z}
E^{0}_l (s)&=\frac{(-1)^{l-1}}{2^{l-1}}\sum^{l-1}_{p=0}\begin{pmatrix} l-1 \\ p\end{pmatrix}(-1)^p \pi^{\frac{p}{2}}\frac{\Gamma\left(s-\frac{p}{2}\right)}{\Gamma(s)}
\zeta(2s-p)\, .
\end{align}
\end{subequations}
This simplification of Epstein functions facilitates a faster analysis of the divergent structure of the effective action.

\subsection{Structure of Divergences}
\label{SD}
In the one-loop contribution (\ref{BVE6}) to the effective action, as already noted in the introduction, besides the standard divergences arising from short-distance effects in Minkowski space—encoded in the poles of the gamma function—there is another potential source of divergences stemming from the discrete sums characterized by the Epstein function. As argued in ~\cite{JPGHIGGS}, these divergences correspond to very high energy effects (UV divergences), which can be interpreted as small-distance effects on the compact manifold. Specifically, these divergences originate from the simple pole of the Riemann zeta function, which governs the singular behavior of the Epstein zeta function in this context.\\

The role played by discrete and continuous sums, as well as their simultaneous regularization through the dimensional regularization scheme, can be seen more clearly in the context of perturbation theory in momentum space. To illustrate this, let us consider an $N$-point Passarino-Veltman scalar function defined, up to some  constants and parametric integrals, by the following loop integral:
\begin{eqnarray}
\sum_{(\underline{k})}\int \frac{d^dk}{(2\pi)^d} \frac{1}{\left(k^2-\Delta^2_{(\underline{k})}\right)^N}&=&\sum_{(\underline{k})}\int \frac{d^dk}{(2\pi)^d} \frac{1}{\left(k^2-\bar{k}^2-\Delta^2_{(\underline{0})}\right)^N}\nonumber \\
&=&\sum_{(\underline{k})}\int \frac{d^dk}{(2\pi)^d} \frac{1}{\left(k_M k^M-\Delta^2_{(\underline{0})}\right)^N}\nonumber \\
&\sim &\Gamma\left(N-2+\frac{\epsilon}{2}\right)\sum^n_{l=1}\begin{pmatrix} n \\ l\end{pmatrix}E^{c^2}_l\left(N-2+\frac{\epsilon}{2}\right)\, ,
\end{eqnarray}
where $k_Mk^M=k_\mu k^\mu-k_{\bar \mu}k_{\bar \mu}=k^2-\bar{k}^2$. Here, $k_{\bar \mu}=\left(\frac{k_1}{R}, \cdots, \frac{k_n}{R}\right)$, with $k_l$ being Fourier indices, is the discrete momentum. In addition, $c^2=\frac{\Delta^2_{(\underline{0})}}{R^{-2}}$, where $\Delta^2_{(\underline{0})}$ depends on external momentum and parametric variables. After evaluating the Feynman parametric integrals, the $c^{2}$ term yields non-local contributions that generally exhibit a complex dependence on the external momentum. Nevertheless, locality can be recovered through a Taylor expansion in the external momentum~\cite{JPGHIGGS,PRDYM}. Note that in our notation, $\bar{k}^2=m^2_{(\underline{k})}$. Since the poles of the $l$-dimensional Epstein function occur at $N-2=\frac{l}{2}, \frac{l-1}{2}, \cdots, -\frac{1}{2}, -\frac{3}{2}, \cdots,$ except zero~\cite{EZF4}, and those of the gamma function at $N-2=0,-1,\cdots$, it is clear that both functions cannot diverge simultaneously. For a fixed $R$ and a large Fourier index $k_{i}$, we enter the UV regime—the short-distance domain on the compact manifold. This is analogous to how a large continuous momentum $k$  corresponds to the standard UV regime or short-distance scales in ordinary 4-dimensional space. Consequently, the renormalization of both classes of divergences is well-motivated. Next, we will explore this within the framework of effective field theories.\\

We now proceed to examine the UV behavior of the Seeley-DeWitt coefficients featured in the effective action~(\ref{BVE6}) for an arbitrary value of $\mathbf{n}$. Our study starts by considering the fundamentally divergent factor that multiplies the Seeley-DeWitt coefficient $a^{\mathbf{kk}}_{\mathbf{n}}(x)$, defined as:

\begin{equation}
\frac{1}{(4\pi \mu^2)^{-\frac{\epsilon}{2}}}\Gamma\left(\mathbf{n}-2+\frac{\epsilon}{2}\right)
\sum_{(\underline{k})}\left(m^2_{(\underline{k})}\right)^{-\left(\mathbf{n}-2+\frac{\epsilon}{2}\right)}\, ,
\end{equation}
which, using Eq.(\ref{HEF}) together with the identity in Eq.(\ref{E0Z}), can be written as:
\begin{eqnarray}
\label{Divn}
\frac{1}{(4\pi \mu^2)^{-\frac{\epsilon}{2}}}\Gamma\left(\mathbf{n}-2+\frac{\epsilon}{2}\right)
\sum_{(\underline{k})}\left(m^2_{(\underline{k})}\right)^{-\left(\mathbf{n}-2+\frac{\epsilon}{2}\right)}&=&\left(R^{-2}\right)^{-(\mathbf{n}-2)}\left(\frac{R^{-2}}{4\pi \mu^2}\right)^{-\frac{\epsilon}{2}}\sum^n_{l=1}\begin{pmatrix} n \\ l\end{pmatrix}\frac{(-1)^{l-1}}{2^{l-1}}\sum^{l-1}_{p=0}\begin{pmatrix} l-1 \\ p\end{pmatrix}(-1)^p \pi^{\frac{p}{2}}\nonumber \\
&\times& \Gamma\left(\mathbf{n}-2-\frac{p}{2}+\frac{\epsilon}{2}\right)\zeta(2\mathbf{n}-4-p+\epsilon)
\end{eqnarray}
This result provides a general framework for understanding how the factor multiplying any Seeley-DeWitt coefficient diverges as a function of the number of extra dimensions $n$. The Gamma and Riemann zeta functions may diverge, yet they do not do so simultaneously within expression (\ref{Divn}). The first pole to appear is that of the zeta function, which is determined by the condition $2\mathbf{n}-4-p=1$. Given that the index $p$ has a maximum value of $n-1$, we find that the divergence arises when $n=2\mathbf{n}-4$. Recall that $2\mathbf{n}$ denotes the dimension associated with the Seeley-DeWitt coefficient $a_{\mathbf{n}}(x)$. This divergence analysis applies only to $\mathbf{n} > 2$; for $\mathbf{n} = 0, 1, 2$, the zeta function is always finite. When \(\mathbf{n} \leq 2\), the gamma function poles become the only source of potential divergences, as suggested by the heat kernel expansion. As previously mentioned, gauge invariance precludes the case $\mathbf{n}=1$. A more detailed discussion of the cases $\mathbf{n}=0$ and $\mathbf{n}=2$ 
are discussed below.\\

The case $\mathbf{n}=0$ corresponds to the zero-point energy contribution in (\ref{EA2}), where the central component is:
\begin{eqnarray}
\label{S1}
\frac{1}{(4\pi \mu^2)^{-\frac{\epsilon}{2}}}\Gamma\left(-2+\frac{\epsilon}{2}\right)\sum^n_{l=1}\begin{pmatrix} n \\ l\end{pmatrix}E^{0}_l\left(-2+\frac{\epsilon}{2}\right)&=&\left(\frac{R^{-2}}{4\pi \mu^2}\right)^{-\frac{\epsilon}{2}}\sum^n_{l=1}\begin{pmatrix} n \\ l\end{pmatrix}\frac{(-1)^{l-1}}{2^{l-1}}\sum^{l-1}_{p=0}\begin{pmatrix} l-1 \\ p\end{pmatrix}(-1)^p \pi^{\frac{p}{2}}\nonumber \\
&\times& \Gamma\left(-2-\frac{p}{2}+\frac{\epsilon}{2}\right)\zeta(-4-p+\epsilon)\, .
\end{eqnarray}
The expression above shows that for odd $p$, the gamma and zeta functions remain convergent. In the case of even $p$, the divergence of the gamma function is compensated by the trivial zeros of the zeta function at the negative even integers. The resulting limit as $\epsilon \to 0$ is finite and non-vanishing. This contrasts with conventional field theories, which typically predict an infinite contribution when massive particles circulate in the loop; here, the energy density is finite and scales as $(R^{-2})^2$. Explicitly, the right-hand side of Eq. (\ref{S1}) for the cases $n=1$ and $n=2$ takes the values $\zeta'(-4)$ and $\frac{\pi}{945} + \frac{3}{2}\zeta'(-4)$, respectively, where $\zeta'$ indicates the first derivative of the Riemann zeta function.\\

Let us now analyze the divergent structure of the KK contribution to the \(a_2(x)\) coefficient. In view of Eq. (\ref{Divn}), we have
\begin{equation}
\label{S2}
\frac{1}{(4\pi \mu^2)^{-\frac{\epsilon}{2}}}\Gamma\left(\frac{\epsilon}{2}\right)\sum^n_{l=1}\begin{pmatrix} n \\ l\end{pmatrix}E^{0}_l\left(\frac{\epsilon}{2}\right)=\left(\frac{R^{-2}}{4\pi \mu^2}\right)^{-\frac{\epsilon}{2}}\sum^n_{l=1}\begin{pmatrix} n \\ l\end{pmatrix}\frac{(-1)^{l-1}}{2^{l-1}}\sum^{l-1}_{p=0}\begin{pmatrix} l-1 \\ p\end{pmatrix}(-1)^p \pi^{\frac{p}{2}}\Gamma\left(-\frac{p}{2}+\frac{\epsilon}{2}\right)\zeta(-p+\epsilon)\, .
\end{equation}
From this result, it is evident that for odd $p$, both functions remain convergent. For even $p$, specifically at $p=0$, the gamma function exhibits a pole while the zeta function is finite, identifying the logarithmic divergence of the $a_2(x)$ coefficient. In contrast, for even integers $p$, the poles of the gamma function are cancelled by the trivial zeros of the zeta function. The values of the above expression for the cases $n=1$ and $n=2$ are $\zeta(\epsilon)\Gamma\left(\frac{\epsilon}{2}\right)$ and $\frac{3}{2}\zeta(\epsilon)\Gamma\left(\frac{\epsilon}{2}\right)+\frac{\sqrt{\pi}}{2}\zeta(-1+\epsilon)\Gamma\left(-\frac{1}{2}+\frac{\epsilon}{2}\right)$, respectively. The divergent part for any number of extra dimensions $n$ is captured by the factor $2 \left(1-\frac{1}{2^n}\right) \zeta(\epsilon)\Gamma\left(\frac{\epsilon}{2}\right)$.\\

We now turn to the divergent behavior of the coefficients $a_3(x)$. By applying the relation (\ref{E0Z}), we obtain
\begin{equation}
\label{S3}
\Gamma\left(1+\frac{\epsilon}{2}\right)\sum^n_{l=1}\begin{pmatrix} n \\ l\end{pmatrix}E^{0}_l\left(1+\frac{\epsilon}{2}\right)=\sum^n_{l=1}\begin{pmatrix} n \\ l\end{pmatrix}\frac{(-1)^{l-1}}{2^{l-1}}\sum^{l-1}_{p=0}\begin{pmatrix} l-1 \\ p\end{pmatrix}(-1)^p \pi^{\frac{p}{2}}\Gamma\left(1-\frac{p}{2}+\frac{\epsilon}{2}\right)\zeta(2-p+\epsilon)\, .
\end{equation}
From this expression, we can see that for $p=0$, both the gamma and zeta functions converge; however, divergences arise for $p \geq 1$. This means that $a_3(x)$ is finite only for one extra dimension $(n=1)$, but possesses divergences for $n \geq 2$. The case of a single extra dimension was previously explored in Ref.~\cite{OPIKK}. In general, according to the relation $n=2\mathbf{n}-4$, the dimension-eight coefficient $a_4(x)$ is finite for $n \leq 3$, while the dimension-ten coefficient $a_5(x)$ is finite for $n \leq 5$, and so on.\\

\subsection{Structure of counterterms and renormalization}
We now address the renormalizability of the theory from an effective field theory perspective~\cite{W,M,D,CPB,JB,GPL}. A peculiarity of theories with universal extra dimensions is that the virtual contributions of KK excitations to standard observables—in our case, to the standard effective action—first arise at the one-loop level. Therefore, although naturally suppressed, these one-loop KK effects are the most significant, as they do not depend on the much larger scale $\Lambda$. In this sector of the effective theory, the compactification scale $R^{-1}$ defines the masses of the KK excitations but does not appear in the vertices emerging from the $(4+n)$-dimensional Yang-Mills Lagrangian. Notably, the vertices emerging from this sector after compactification possess mass dimensions less than or equal to four. Vertices with dimensions greater than four—which are non-renormalizable in the power-counting sense or Dyson's sense—arise exclusively from the terms $\frac{\lambda_{\textbf{d}}}{\Lambda^{\textbf{d}}}\,{\cal L}^{(\textbf{d}+d)}$, which are proportional to positive powers of $\frac{1}{\Lambda}$ or $\frac{1}{\Lambda}\left(\frac{R^{-1}}{\Lambda}\right)$. The fact that $R^{-1}$ appears only as an essential part of the KK masses implies that this scale belongs to the category of relevant parameters. Generally, parameters in an effective field theory are classified into three categories: relevant (positive mass dimension), marginal (dimensionless), and irrelevant (negative mass dimension). In our case, $\Lambda$ determines the irrelevant parameters of the theory. The effective theory is valid only for energies $E< \Lambda$. Since $R^{-1}$ is a relevant parameter, we may consider energies $E$ both smaller and larger than this scale. In the theory at hand, the relevant parameters are characterized by $R^{-1}$, the marginal by the gauge coupling $g$, and the irrelevant by $\frac{\lambda_{\textbf{d}}}{\Lambda^{\textbf{d}}}$.\\

In view of the above, it would appear that by restricting loops to include only interactions that are renormalizable in the Dyson sense, no counterterms are required beyond those already prescribed by standard Yang-Mills theory. As established in previous work~\cite{PRDYM,PRDQED,JPGHIGGS}, the primary challenge in obtaining loop-level predictions for Kaluza-Klein (KK) theories lies not in the presence of Dyson-non-renormalizable interactions, but rather in the existence of an infinite spectrum of fields. As shown throughout this work, the KK excited modes yield one-loop contributions proportional to both discrete and continuous infinite sums; while both can diverge, they do not do so simultaneously. By employing dimensional regularization, it has been demonstrated that these discrete sums can be elegantly expressed in terms of regularized multidimensional Epstein zeta functions. The divergences arising from continuous and discrete sums manifest as poles of the Gamma and Epstein functions, respectively. Crucially, the divergences originating from the discrete sums are identified as genuine UV effects, as they are linked to short-distance physics within the compact manifold. Under the modern renormalization paradigm~\cite{W,M,D,CPB,JB,GPL}, these can be systematically removed from physical amplitudes. Consequently, two distinct types of UV divergences emerge in these theories, corresponding to the two underlying spaces: the standard four-dimensional Minkowski space and the compact manifold.\\

We now illustrate the aforementioned concepts by identifying the counterterms up to the order of the Seeley-DeWitt coefficients $a_3(x)$ derived above. Up to this order, the effective action (\ref{EA2}) can be written as follows:
\begin{equation}
\label{EA3}
\Gamma[\bar{A}^{(\underline{0})a}_\mu]=\int d^4x \left(-\frac{1}{4} \bar{F}^{(\underline{0})a}_{\mu \nu} \bar{F}^{(\underline{0})a \mu \nu} +{\cal L}^{\mathbf{d}=6}+
{\cal L}_{\textbf{1-loop}}+{\cal L}_{\textbf{c.t.}} \right)\, .
\end{equation}
In the above expression,
\begin{equation}
{\cal L}^{\mathbf{d}=6}=\alpha_{DF}\left(\bar{D}^{(\underline{0})}_\rho \bar{F}^{(\underline{0})}_{\mu \nu}\right)^a\left(\bar{D}^{(\underline{0})\rho} \bar{F}^{(\underline{0})\mu \nu}\right)^a+\alpha_{3F}f^{abc}\bar{F}^{(\underline{0})a}_{\mu \nu}\bar{F}^{(\underline{0})b\nu \rho}\bar{F}^{(\underline{0})c\mu}_{\rho}\, ,
\end{equation}
where we introduce the parameters $\alpha_{DF}\equiv \frac{\lambda_{DF}}{\Lambda^2}$ and $\alpha_{3F}\equiv \frac{\lambda_{3F}}{\Lambda^2}\left(\frac{R^{-1}}{2\pi \Lambda}\right)^{\frac{n}{2}}$, which have units of inverse mass squared. Such terms arise from the compactification of their higher-dimensional counterparts in $4+n$ dimensions.\\

On the other hand, the one-loop effects characterized by the Seeley-DeWitt coefficients $a_0$, $a_2(x)$, and $a_3(x)$ are given by:
\begin{eqnarray}
\label{1L}
{\cal L}_{\textbf{loop}}&=&f_0(n) \left(R^{-2}\right)^2+\left(\frac{g^2}{16\pi^2}\right)\left[f^{\textbf{s}}_2+f^{\textbf{kk}}_2 \sum^n_{l=1}\begin{pmatrix} n \\ l\end{pmatrix}E^0_l\left(\frac{\epsilon}{2}\right) \right]\left(\frac{R^{-2}}{4\pi \mu^2}\right)^{-\frac{\epsilon}{2}}\Gamma\left(\frac{\epsilon}{2}\right)\frac{1}{4}
\bar{F}^{(\underline{0})a}_{\mu \nu}\bar{F}^{(\underline{0})a\mu \nu}\nonumber \\
&&+\frac{1}{R^{-2}}\left(\frac{g^2}{32\pi^2}\right)\sum^n_{l=1}\begin{pmatrix} n \\ l\end{pmatrix}\left(\frac{R^{-2}}{4\pi \mu^2}\right)^{-\frac{\epsilon}{2}}\Gamma\left(1+\frac{\epsilon}{2}\right)E^0_l\left(1+\frac{\epsilon}{2}\right)\nonumber \\
&&\times \left[f^{\textbf{kk}}_{3D}\left(\bar{D}^{(\underline{0})}_\rho \bar{F}^{(\underline{0})}_{\mu \nu}\right)^a\left(\bar{D}^{(\underline{0})\rho} \bar{F}^{(\underline{0})\mu \nu}\right)^a+gf^{\textbf{kk}}_{3F}f^{abc}\bar{F}^{(\underline{0})a}_{\mu \nu}\bar{F}^{(\underline{0})b\nu \rho}\bar{F}^{(\underline{0})c\mu}_{\rho}   \right]\, ,
\end{eqnarray}
where
\begin{subequations}
\begin{align}
f^{\textbf{s}}_2&=\left(\frac{11}{3}\right)c_A\, , \, \, \, \, \, f^{\textbf{kk}}_2=\left(\frac{22-n}{6}\right)c_A\, , \\
f^{\textbf{kk}}_{3D}&=\left(\frac{18-n}{120}\right)c_A\, , \, \, \, \, \, f^{\textbf{kk}}_{3F}=\left(\frac{478-n}{240}\right)c_A\, ,
\end{align}
\end{subequations}
with $c_A=N$ for $SU(N)$. It should be noted that we have not included in (\ref{1L}) those terms that diverge in the limit $m_{(\underline{0})} \to 0$. In addition, 
\begin{equation}
f_0(n)=\frac{(2+n)(N^2-1)}{32\pi^2}\sum^n_{l=1}\begin{pmatrix} n \\ l\end{pmatrix}\frac{(-1)^{l-1}}{2^{l-1}}\sum^{l-1}_{p=0}\begin{pmatrix} l-1 \\ p\end{pmatrix}(-1)^p \pi^{\frac{p}{2}}\Gamma\left(-2-\frac{p}{2}+\frac{\epsilon}{2} \right)\zeta(-4-p+\epsilon)\, .
\end{equation}
As stated, this expression converges for any number of extra dimensions $n$. It is worth noting that this outcome introduces a boundary-induced mechanism that closely mirrors the physics of the Casimir effect, where finite geometries alter the quantum vacuum structure~\cite{EC1,EC2}. In our framework, within the context of Quantum Field Theory with Universal Extra Dimensions, imposing Dirichlet boundary conditions over the compact manifold restricts the fields into a discrete Kaluza-Klein spectrum~\cite{OPRM}. When evaluating the zero-point energy density via the covariant Barvinsky-Vilkovisky heat-kernel expansion, this topological constraint leads to the cancellation of the leading quartic divergence. Consequently, a naturally finite vacuum energy density emerges as a consequence of the compactification geometry. While a comprehensive exploration of this field-theoretic parallel lies beyond the immediate scope of this work, it highlights a deep, formal connection to boundary-dependent quantum vacuum phenomena.\\

The structure of the counterterm is determined by gauge invariance:
\begin{eqnarray}
\label{CT}
{\cal L}_{\textbf{c.t.}}&=&-\frac{\delta_A}{4} \bar{F}^{(\underline{0})a}_{\mu \nu} \bar{F}^{(\underline{0})a \mu \nu}+\left(Z_{DF}Z_A-1 \right)\alpha_{DF}\left(\bar{D}^{(\underline{0})}_\rho \bar{F}^{(\underline{0})}_{\mu \nu}\right)^a\left(\bar{D}^{(\underline{0})\rho} \bar{F}^{(\underline{0})\mu \nu}\right)^a\nonumber \\
&&+\left(Z_{3F}Z^{\frac{3}{2}}_A-1 \right)\alpha_{3F}f^{abc}\bar{F}^{(\underline{0})a}_{\mu \nu}\bar{F}^{(\underline{0})b\nu \rho}\bar{F}^{(\underline{0})c\mu}_{\rho}\, .
\end{eqnarray}
The bare and renormalized quantities are related by:
\begin{subequations}
\begin{align}
\bar{A}^{(\underline{0})a}_{B\mu}&=Z^{\frac{1}{2}}_A\bar{A}^{(\underline{0})a}_{\mu}\, , \, \, \, g_B=Z_g g\, , \\
\alpha_{DFB}&=Z_{DF}\, \alpha_{DF}\, , \, \, \, \alpha_{3FB}=Z_{3F}\, \alpha_{3F}\, .
\end{align}
\end{subequations}
Manifest gauge invariance implies $Z_g=Z^{-\frac{1}{2}}_A$ and, consequently, $\bar{F}^{(\underline{0})a}_{B\mu \nu}=Z^{\frac{1}{2}}_A \bar{F}^{\underline{0})a}_{\mu \nu}$ and $\bar{D}^{(\underline{0})}_{B\rho}\bar{F}^{\underline{0})a}_{B\mu \nu}=Z^{\frac{1}{2}}_A \bar{D}^{(\underline{0})}_{\rho}\bar{F}^{\underline{0})a}_{\mu \nu}$. The six-dimensional counterterms absorb UV divergences related to small-distance effects on the compact manifold. Additionally, they capture UV effects from Minkowski space when higher-dimensional interactions (greater than four) are included in the loop.

\section{The beta function}
\label{BF} We next investigate the dependence of the beta function for $g$ on extra dimensions. Specifically, we explore the sensitivity to the number of dimensions—a feature not thoroughly examined in previous reports~\cite{PRDQED,PRDYM}. In the Minimal Substraction Scheme (MS), the beta function is determined by:
\begin{equation}
\beta(g)=g^2 \frac{da_1}{dg}\, ,
\end{equation}
where $a_1(g)$ is the residue of the pole in the renormalization constant $Z_g$. At the one-loop level in the MS scheme, $Z_g$ is given by:
\begin{equation}
Z_g=1+\frac{a_1(g)}{\epsilon}\, .
\end{equation}

\begin{figure}
\centering\includegraphics[width=3.0in]{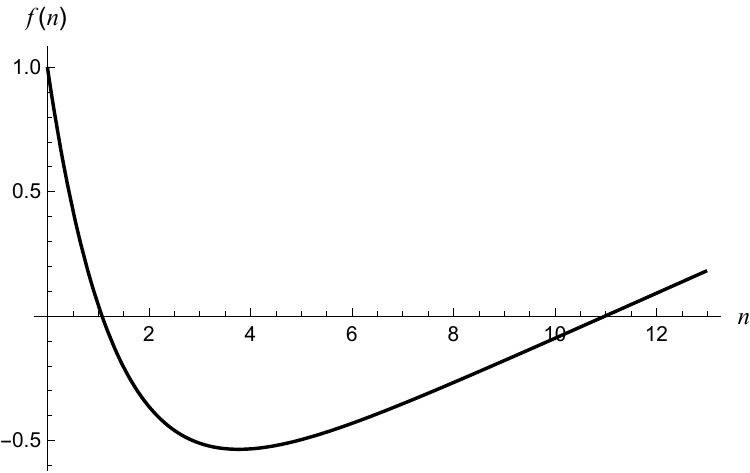}
\caption{\label{fig1}The ratio $f(n)=\frac{\beta_{4+n}(g)}{\beta_{(\underline{0})}(g)}$ as a function of the number of extra dimensions $n$.}
\end{figure}

Now, from Eqs.~(\ref{1L}) and (\ref{CT}), we can see that the renormalización constant $Z_A$ in the MS scheme is given by
\begin{equation}
Z_A=1+\left(\frac{g^2}{16\pi^2}\right) \left[f^{\textbf{s}}_2+f^{\textbf{kk}}_2\, 2\left(1-\frac{1}{2^n}\right)\zeta(\epsilon)\right] \left(\frac{2}{\epsilon}\right)\, .
\end{equation}
Using this expression and the relation $Z_g=Z^{-\frac{1}{2}}_A$, we obtain the residue of the pole for the renormalization constant
$Z_g$:
\begin{equation}
a_1=-\frac{g^2c_A}{16\pi^2}\frac{1}{2}\left[\frac{11}{3}+\frac{22-n}{3}2\left(1-\frac{1}{2^n}\right)\zeta(0)  \right]\, ,
\end{equation}
from which the beta function follows:
\begin{equation}
\beta_{4+n}(g)=\beta_{(\underline{0})}(g)f(n)\, ,
\end{equation}
where $\beta_{(\underline{0})}(g)$ is the standard result
\begin{equation}
\beta_{(\underline{0})}(g)=-\frac{g^3}{16\pi^2}\frac{11c_A}{3}\, ,
\end{equation}
while
\begin{equation}
\label{fn}
f(n)=1-\frac{22-n}{11}\left(1-\frac{1}{2^n}\right)\, .
\end{equation}
This result is obtained by employing the identity $\zeta(0)=-\frac{1}{2}$, which stems from the regularization of the infinite sum over Kaluza-Klein excitations. This negative zeta value generates a screening effect with critical implications for the evolution of the beta function. Notably, the beta function exhibits a critical dependence on the number of extra dimensions $n$. As it can be appreciated from Fig.~\ref{fig1}, for $n=1$, the massive KK modes exert a screening effect that competes with the self-interaction of the standard  gauge fields; however, the beta function remains negative, preserving asymptotic freedom. A fundamental transition occurs at $n=2$, where the cumulative contribution of the KK tower triggers a sign reversal. At this point, the screening effect dominates, causing the beta function to become positive. This shift implies that for $n\geq 2$, the theory loses its ultraviolet fixed point and instead develops a Landau pole, fundamentally altering the high-energy behavior of the coupling constant $g$. Intriguingly, our analysis reveals that the loss of asymptotic freedom is not permanent as $n$ increases. For $n\geq 11$, the beta function undergoes a second sign reversal, recovering its negative value.\\

\begin{figure}
\centering\includegraphics[width=4.5in]{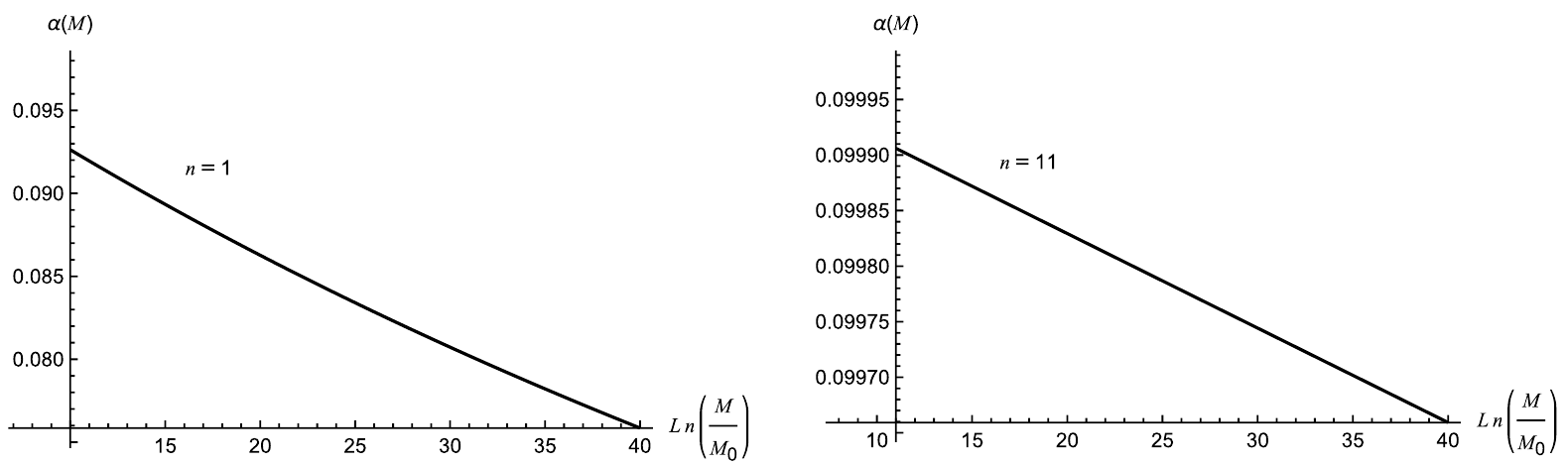}
\caption{\label{fig2}Behavior of the coupling constant $\alpha(M)$ against $\ln(M/M_0)$ for $n=1, 11$. The asymptotic decay toward zero at high energy scales confirms asymptotic freedom.}
\end{figure}

\begin{figure}
\centering\includegraphics[width=4.5in]{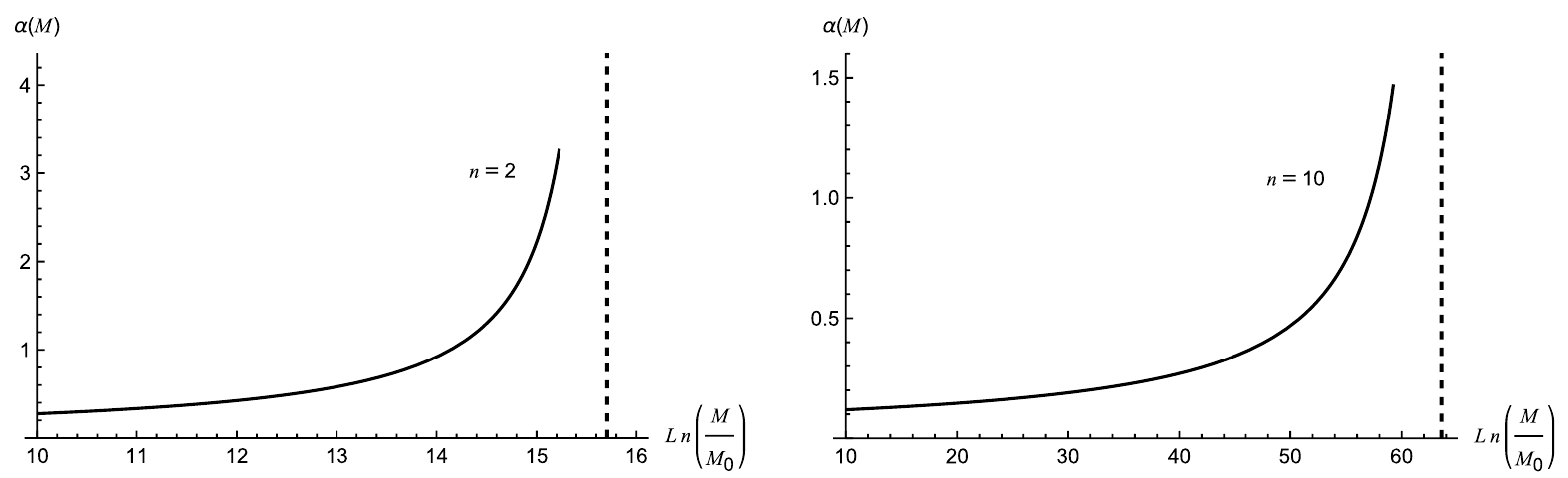}
\caption{\label{fig3} Running of $\alpha(M)$ versus $\ln(M/M_0)$ for $n=2, 10$. The divergence at high energies signals the loss of asymptotic freedom. The vertical line marks the Landau pole.}
\end{figure}

The evolution of the beta function with respect to the number of extra dimensions reveals a complex, non-monotonic behavior that challenges the standard intuition of screening effects. While it is expected that a higher density of Kaluza-Klein (KK) states would progressively drive the theory toward a non-perturbative regime, our results show two distinct transition points:\\

\noindent \textbf{ The Screening Transition ($n=2$).}
As $n$ increases from 1 to 2, the cumulative contribution of the KK excitations (regularized via $\zeta(0)=-\frac{1}{2}$) surpasses the self-interaction of the standard gauge fields. This leads to a sign reversal where the beta function becomes positive, signaling a loss of asymptotic freedom. In this regime ($2\leq n \leq 10$), the theory behaves like a mass-independent QED-like model, where the coupling constant grows at high energies, potentially leading to the formation of a Landau pole. The Landau pole is given by
\begin{equation}
\label{LP}
\Lambda_{\text{Landau}}(n)=M_0\exp\left(\frac{1}{2|b_0|\alpha (M_0)}\right)\, ,
\end{equation}
where $\alpha=\frac{g^2}{4\pi}$ and
\begin{equation}
b_0=\left(\frac{11c_A}{3}\right)\left[\frac{f(n)}{4\pi}\right]\, ,
\end{equation}
with $M_0$ the reference energy scale.\\

\noindent \textbf{The Asymptotic Recovery ($n\geq 11$).}
Remarkably, this trend does not persist indefinitely. For $n \geq 11$, we observe a second sign reversal where the beta function recovers its negative sign. This recovery suggests that in high-dimensional settings, the regularized sum of the KK tower undergoes a phase shift that restores the dominance of the anti-screening properties of the standard gauge sector.\\

The aforementioned behavior of the beta function can be explained as a competition between the gauge $A^{(\underline{k})a}_\mu$ and scalar $A^{(\underline{k})a}_{\bar \mu}$ KK excitations. This is evident from the factor  $\frac{22-n}{11}$ within the function $f(n)$ in Eq.(\ref{fn}), which dictates the sign change of the beta function. In this expression, the value 22 is associated with the gauge KK fields (including their ghost fields), while $-n$ corresponds to the scalar contributions. Due to the minus sign preceding this factor in $f(n)$ —stemming from $\zeta(0)$—the gauge fields produce a screening effect, whereas the scalars generate anti-screening. Note that this balance is further modulated by the factor $\left( 1-\frac{1}{2^n}\right)$, which remains positive for all values of $n$.\\

To illustrate how asymptotic freedom is lost and subsequently restored as the number of extra dimensions $n$ increases, we analyze the behavior of the coupling constant as a function of energy. At the one-loop level, the solution of $M\frac{dg}{dM}=\beta_{4+n}(g)$ is given by:
\begin{equation}
\alpha(M^2)=\frac{\alpha(M^2_0)}{1+b_0\alpha(M^2_0)\ln\left(\frac{M^2}{M^2_0}\right)}\, .
\end{equation}
Using $N=3$ and $\alpha(M^2_0)=10^{-1}$ as reference data, we analyze the behavior of $\alpha(M)$ as a function of  $\ln\left(\frac{M}{M_0}\right)$ for various values of the extra dimensions $n$. The behavior of $\alpha(M)$ as a function of $\ln\left(\frac{M}{M_0}\right)$ is displayed in Figs.~\ref{fig2} and \ref{fig3} for $n=1, 11$ and $n=2, 10$, extra dimensions, respectively. Fig.~\ref{fig2} illustrates that $\alpha(M)$ decreases with energy, establishing asymptotic freedom and a UV-safe behavior (no Landau pole) for $n=1$ and $n\geq 11$. In contrast, Fig.~\ref{fig3} displays an increasing coupling for $2 \leq n \leq 10$, triggering a Landau pole that drives the theory into a strongly interacting regime. Using Eq.(\ref{LP}), we find that the lowest and highest values of the Landau-pole are reached for $n=4$ and $n=10$, respectively:

%we find that the lowest and highest values ​​of the Landau poles are reached for $n=4$ and $n=10$, respectively:
\begin{subequations}
\begin{align}
\Lambda_{Landau}(4)&=(4.41\times 10^4) M_0\, , \\
\Lambda_{Landau}(10)&=(4.08\times 10^{27})M_0\, .
\end{align}
\end{subequations}
These results show that the location of the Landau pole depends strongly on the number of extra dimensions and that it can arise at relatively very high energies, even in the case of a modest reference scale $M_0=10^2 \text{ GeV}$. In particular, for higher values of $n$, the pole position far exceeds the standard four-dimensional Planck scale $10^{19} \text{ GeV}$. This indicates that quantum gravitational effects would dominate and inevitably modify the running of the coupling long before the Landau pole is ever reached.

\section{Conclusions}
\label{C} In this paper, we investigated the one-loop impact of $n$ flat extra dimensions on the effective action of a pure Yang-Mills theory, quantized via the Batalin-Vilkovisky or BRST formalism. To study the one-loop effects of the standard fields and the KK excitations on the effective action, a manifestly covariant gauge-fixing procedure that preserves the standard $SU(N,{\cal M}^{4})$ symmetry was introduced. Specifically, the standard contributions were fixed using the BFM, whereas for the KK excitations, we took advantage of the fact that they transform as matter fields in the adjoint representation of this group.\\

The non-local covariant Barvinsky-Vilkovisky expansion for the trace of the heat kernel was successfully applied to calculate the functional determinants arising from the integration of the standard $Q_{\mu }^{(\underline{0})a}$ and KK $\{A^{(\underline{k})a}_\mu, A^{(\underline{k})a}_G, A^{(\underline{k})a}_{\bar{n}}\}$ quantum fluctuations. Furthermore, the local limit $(s \to 0)$ was implemented, allowing for the recovery of the Schwinger-DeWitt expansion and the analysis of the UV behavior of the theory through the Seeley-DeWitt coefficients. The divergences arising from both the standard and compact dimensions were regularized using dimensional regularization. In the former case, the divergences appear as poles of the Gamma function, whereas in the latter, they arise from the poles of the Epstein zeta functions. The Seeley–DeWitt coefficients invariant under the standard symmetries were identified and classified according to their origin, namely, whether they were induced by standard or KK effects.\\

We presented the derivation of the well-known standard contributions to the Seeley-DeWitt coefficient $a_2(x)$, linking them to the logarithmic divergence and coupling constant $g$ renormalization. We also analyzed the vanishing zero-point energy contribution from $a_{0}$ due to the scaleless nature of pure Yang-Mills theory, the absence of $a_1(x)$ due to  gauge invariance, and how non-local effects prevented the inclusion of higher-order coefficients $a_{\textbf{n}}(x)$, $\textbf{n}\geq 3$.\\

Regarding KK effects, the Seeley-DeWitt coefficients were explicitly calculated up to order $a_3(x)$ and analyzed qualitatively for higher orders. Results show that all coefficients receive local non-trivial contributions, except for the coefficient $a_1(x)$, which vanishes due to gauge invariance. We paid special attention to the presence of divergences in the coefficients of mass dimension six or higher, which may arise from the extra dimensions. It was found that, in contrast to the standard scenario, the KK contribution to the vacuum energy density is surprisingly finite. This finiteness results from the compensation of the Gamma function poles by the trivial zeros of the Riemann zeta function. The resemblance of this result to the Casimir effect was commented. The divergent structure of the coefficient $a_2(x)$ is captured by a factor of the form $\zeta (\epsilon )\Gamma \left(\frac{\epsilon }{2}\right)$. In the limit $\epsilon\to 0$, the negative value $\zeta(0)=-\frac{1}{2}$ induces a screening effect. The six-dimensional coefficient $a_3(x)$ is given by a linear combination of two independent Lorentz- and gauge-invariant structures, characterized by a product of the Gamma and Epstein zeta functions. While these functions converge for the case of a single extra dimension, the Epstein function diverges for $n\geq 2$. In general, divergences arise when the number of extra dimensions satisfies $n \geq 2\mathbf{n}-4$, where $2\mathbf{n}$ denotes the dimension of the Seeley-DeWitt coefficient. We would like to emphasize that the divergences characterizing the Seeley-DeWitt coefficients of mass dimension six or higher arise from poles of the Epstein zeta functions and are associated with short-distance effects on the compact manifold. Therefore, their renormalization within the effective field theory approach is well-motivated. Because invariants of all dimensions consistent with the underlying symmetries are already present, the theory naturally includes the parameters necessary to absorb these divergences.\\

The beta function of the coupling constant $g$ was examined by incorporating the new contributions from the KK excitations. Although the screening effect induced by the negative value $\zeta(0)=-\frac{1}{2}$ preserves asymptotic freedom for $n=1$, it leads to its loss for $2\leq n\leq 10$, before it is eventually restored for $n\geq 11$. The loss of asymptotic freedom at $n=2$ and its subsequent restoration for $n\geq 11$ stem from a competition between different KK modes. Specifically, due to the factor $\zeta(0)=-\frac{1}{2}$, gauge KK excitations (and their ghosts) compete with scalar KK excitations (physical scalars and pseudo-Goldstone bosons), inducing screening and anti-screening effects, respectively. For a reference energy on the order of the electroweak scale, the Landau poles occurring for $2\leq n \leq 10$ emerge within the range $10^7\text{ GeV} \leq \Lambda_{\text{Landau}} \leq 10^{30}\text{ GeV}$. Consequently, these poles lie 12 orders of magnitude below and 11 orders of magnitude above the Planck scale, respectively. These results indicate that these theories maintain perturbativity over a considerably wide energy range.

\section*{Acknowledgments}
We acknowledge financial support from SECIHTI (Secretar\'\i a de Ciencia, Humanidades, Tecnolog\'\i a e Innovaci\' on) and SNII (Sistema Nacional de Investigadoras e Investigadores) (M\' exico). We also acknowledge financial support from Vicerrector\'\i a de Investigaci\' on y Estudios de Posgrado, Benemérita Universidad Autónoma de Puebla, through Project No. 100525129-VIEP2026.

\end{document}